\documentclass[pra,aps,twocolumn,nobalancelastpage,superscriptaddress,colorinlistoftodos,floatfix, 10pt]{revtex4-2}

\usepackage[utf8]{inputenc}
\usepackage[T1]{fontenc}
\usepackage[english]{babel}
\usepackage{csquotes}
\usepackage{comment}

\usepackage{amssymb}
\usepackage{amsmath}
\usepackage{physics}
\usepackage{amsfonts}
\usepackage{relsize}
\usepackage{bm}
\usepackage{braket}
\usepackage{dsfont}

\usepackage[margin=2cm]{geometry}

\usepackage{siunitx}
\DeclareSIUnit{\bits}{bits}
\DeclareSIUnit{\dBc}{dBc}
\DeclareSIUnit{\dBm}{dBm}
\DeclareSIUnit{\sample}{Sa}
\DeclareSIUnit{\snu}{SNU}
\DeclareSIUnit{\baud}{Baud}

\usepackage{graphicx}
\graphicspath{{./figures/}}
\usepackage{pgf}
\usepackage{float}

\everymath=\expandafter{\the\everymath\displaystyle}
\usepackage[caption=false]{subfig}

\usepackage{array}
\usepackage{multirow}
\usepackage{makecell}
\usepackage{longtable}
\usepackage{booktabs}

\usepackage[hidelinks]{hyperref}
\usepackage{natbib}
\newcommand{\proj}[1]{ |#1  \rangle \langle#1| }

\newcommand{\half}{\frac{1}{2}}

\newcommand{\mdd}[4]{\left(
\begin{array}{cc}
#1 & #2 \\
#3 & #4 \\
\end{array}
\right)}

\newcommand{\nr}{\mathbb{R}}

\newcommand{\evm}{\mathrm{EVM}}

\usepackage[dvipsnames]{xcolor}

\date{}

\usepackage{glossaries-extra}
\setabbreviationstyle[acronym]{long-short}
\glsdisablehyper
\newacronym{qrng}{QRNG}{quantum random number generator}
\newabbreviation{qkd}{QKD}{quantum key distribution}
\newabbreviation{dvqkd}{DV-QKD}{discrete-variable quantum key distribution}
\newabbreviation{cvqkd}{CV-QKD}{continuous-variable quantum key distribution}
\newabbreviation{dsp}{DSP}{digital signal processing}
\newabbreviation{dac}{DAC}{digital-to-analog converter}
\newabbreviation{adc}{ADC}{analog-to-digital converter}
\newabbreviation{pbs}{PBS}{polarizing beam splitter}
\newabbreviation{lo}{LO}{local oscillator}
\newabbreviation{qci}{QCI}{quantum communication infrastructure}
\newabbreviation{mbc}{MBC}{modulator bias controller}
\newabbreviation{voa}{VOA}{variable optical attenuator}
\newabbreviation{skr}{SKR}{secret key rate}
\newabbreviation{snr}{SNR}{signal to noise ratio}
\newabbreviation{rrc}{RRC}{root raised cosine}
\newabbreviation{llo}{LLO}{local local oscillator}
\newabbreviation{srrc}{SRRC}{square root raised cosine}
\newabbreviation{evm}{EVM}{error vector magnitude}
\newabbreviation{bs}{BS}{beam splitter}
\newabbreviation{tlo}{TLO}{transmitter local oscillator}
\newabbreviation{cots}{COTS}{commercial-off-the-shelf}
\newabbreviation{pc}{PC}{polarization controller}
\newabbreviation{povm}{POVM}{positive operator-valued measure}
\newabbreviation{fpga}{FPGA}{field programmable gate array}
\newabbreviation{bpd}{BPD}{balanced photo-detector}
\newabbreviation{mls}{MLS}{maximum length sequence}
\newabbreviation{snu}{SNU}{shot noise units}
\newabbreviation{psd}{PSD}{power spectral density}
\newabbreviation{awgn}{AWGN}{additive white gaussian noise}
\newabbreviation{apc}{APC}{automatic polarization controller}

\usepackage{tikz}
\usetikzlibrary{arrows.meta, positioning, shapes, fit, decorations.markings}

\begin{document}
\title{A self-monitoring CV-QKD transceiver architecture with integrated quantum random number generation}

\author{Thomas Liege}
\thanks{Tommaso Bertapelle and Thomas Liege are co-first authors and contributed equally to this work.}
\affiliation{Sorbonne Université, CNRS, LIP6, 75005 Paris, France}
\affiliation{ONERA, DOTA, Paris Saclay University, F-92322 Châtillon, France}

\author{Tommaso Bertapelle}
\thanks{Tommaso Bertapelle and Thomas Liege are co-first authors and contributed equally to this work.}
\affiliation{Dipartimento di Ingegneria dell'Informazione, Universit\`a degli Studi di Padova, via Gradenigo 6B, IT-35131 Padova, Italy}

\author{Alexis Rosio}
\affiliation{Sorbonne Université, CNRS, LIP6, 75005 Paris, France}

\author{Giuseppe Vallone}
\affiliation{Dipartimento di Ingegneria dell'Informazione, Universit\`a degli Studi di Padova, via Gradenigo 6B, IT-35131 Padova, Italy}
\affiliation{Padua Quantum Technologies Research Center, Universit\`a degli Studi di Padova, via Gradenigo 6A, IT-35131 Padova, Italy}

\author{Eleni Diamanti}
\affiliation{Sorbonne Université, CNRS, LIP6, 75005 Paris, France}

\author{Paolo Villoresi}
\affiliation{Dipartimento di Ingegneria dell'Informazione, Universit\`a degli Studi di Padova, via Gradenigo 6B, IT-35131 Padova, Italy}
\affiliation{Padua Quantum Technologies Research Center, Universit\`a degli Studi di Padova, via Gradenigo 6A, IT-35131 Padova, Italy}

\author{Marco Avesani}
\affiliation{Dipartimento di Ingegneria dell'Informazione, Universit\`a degli Studi di Padova, via Gradenigo 6B, IT-35131 Padova, Italy}
\affiliation{Padua Quantum Technologies Research Center, Universit\`a degli Studi di Padova, via Gradenigo 6A, IT-35131 Padova, Italy}

\author{Yoann Piétri}
\email{Yoann.Pietri@lip6.fr}
\affiliation{Sorbonne Université, CNRS, LIP6, 75005 Paris, France}
\affiliation{Dipartimento di Ingegneria dell'Informazione, Universit\`a degli Studi di Padova, via Gradenigo 6B, IT-35131 Padova, Italy}
\date{\today}

\begin{abstract}
    With the rapid development of \gls{cvqkd} systems, it is necessary to improve scalability and performance on high-attenuation channels without increasing hardware complexity. 
    To this end, we propose a \gls{cvqkd} transceiver architecture, based on a coherent detection at Alice's side, allowing to precisely estimate in real-time Alice's signal modulation variance. 
    The proposed architecture additionally enables the integration of a \gls{qrng} in the setup, as well as the real-time estimation of the preparation excess noise, which we characterize with the \gls{evm} that we propose as a new performance parameter for \gls{cvqkd}. 
    We report on an experimental \gls{cvqkd} system achieving an average secret key rate of \SI{1.98}{\mega\bit\per\second} with trusted transmitter noise over \SI{20}{\kilo\meter} of fiber, operating with a source-device-independent \gls{qrng} achieving a generation rate of \SI{32.74}{\giga\bit\per\second}. 
    In our implementation, the noise due to transmitter hardware imperfections represented on average \SI{15.2}{\percent} of the total measured excess noise, and accounting for it boosts the average secret key rate by \SI{28}{\percent} in a trusted noise model.
\end{abstract}

\maketitle

\glsresetall
\section{Introduction}

\Gls{qkd} is one of the most mature uses of quantum principles in technology, allowing two trusted parties to share a secret key through an untrusted quantum channel and a publicly authenticated classical link.
Since the first proposal in $1984$, the field has made significant advances in both theory and experiments, whether conducted under laboratory conditions or within deployed fiber and free-space infrastructures.
\gls{qkd} protocols are typically categorized according to how information is encoded: \gls{dvqkd} uses discrete degrees of freedom, such as single‑photon polarization, whereas \gls{cvqkd} encodes information in continuous degrees of freedom, namely the quadratures of the electromagnetic field~\cite{diamanti2015distributing, zhang2024continuous}.
Both families of protocols have their practical advantages and disadvantages, with \gls{cvqkd} featuring high data rates and compatibility with standard off-the-shelf telecommunications equipment.
Yet, it is more sensitive to losses than \gls{dvqkd}, which remains the best choice for long-distance \gls{qkd} connections, for instance intercity links.

Implementations of \gls{cvqkd} systems have become increasingly practical as the technology matures.
Indeed, several recent experiments have made significant progress in achieving high key rates~\cite{wang2025high}, also over hundreds of kilometers by using advanced phase-noise or polarization-shift compensation techniques~\cite{pi2023sub, hajomer2024long}, together with the demonstration of coexistence of \gls{cvqkd} with classical communication or other \gls{qkd} protocols~\cite{hajomer2025coexistence, sabatini2026}.
Moreover, \gls{cvqkd} was experimentally shown to be feasible in free space, under challenging environments~\cite{li2020free, zheng2025free}, and in \gls{qkd} intermodal networks~\cite{hajomer2026squeezedcoherentstatequantumkey}.
Nevertheless, to build a practical deployable system, some important challenges need to be addressed. 
In particular, the parameters, both trusted and untrusted, required for the key length computation must be directly estimated from the data shared during the exchange, and the quantum random number generator must keep up with the high data rate of the transmitter.
To meet these goals, we propose a new architecture integrating a coherent receiver into the transmitter.
Beyond addressing the aforementioned challenges, this architectural choice opens new possibilities. 
First, the classical \gls{evm} metric~\cite{shafik2006error}, easily calculated with a coherent receiver, can be adapted for quantum applications to estimate hardware imperfections. 
Second, a \gls{cvqkd} transmitter equipped with a coherent detection scheme can function effectively as a transceiver, since a similar kind of detection scheme is already used on the receiver side.
Together, all these additional functionalities enhance the versatility, robustness, and operational applicability of the \gls{qkd} system.

To realize our architecture, in this work, we propose a low-cost transceiver design built entirely from \gls{cots} hardware, incorporating a phase-diverse heterodyne receiver. 
This design allows for: secure random number generation with a source-device-independent \gls{qrng} scheme, direct estimation of the prepared quantum states' mean photon number for parameter estimation even in the presence of strong classical signals required for \gls{dsp}, and evaluation of the excess noise introduced by the transmitter itself (referred to as preparation excess noise in this work).
We experimentally achieve a generation rate of \SI{32.74}{\giga bit/\second} for the \gls{qrng}, which is largely sufficient for our \gls{cvqkd} system, and a \gls{skr} of \SI{1.96}{\mega bit/\second} when accounting for the preparation excess noise with \SI{5.5}{dB} of losses.
This represents an average improvement of \SI{28}{\percent} with respect to the untrusted source noise case, where we obtain a \gls{skr} of \SI{1.53}{\mega bit/\second}.

The rest of the work is structured as follows: in Sec.~\ref{sec:versatile}, we present the proposed self-monitoring transceiver architecture, detailing the use of the coherent heterodyne receiver as a \gls{qrng} (Sec.~\ref{ssec:qrng_source})
and as a means to determine the prepared states’ mean photon number (Sec.~\ref{ssec:mean_phot_estim}) and \gls{evm} (Sec.~\ref{sec:evm}).
The experimental results are reported and commented in Sec.~\ref{sec:results} and the work is finally concluded in Sec.~\ref{sec:conclusion}.
\section{SELF-MONITORING TRANSCEIVER}\label{sec:versatile}
The self-monitoring transceiver scheme that we propose is designed and built entirely from \gls{cots} hardware and integrates a coherent receiver along with the transmitter.
Incorporating such a device has several benefits, as a \gls{cvqkd} receiver already uses a similar detection scheme.
A device equipped with both can use the coherent detector to measure the incoming quantum states sent through the quantum channel when configured as a receiver, or, when switched to transmitter mode, gather key information concerning the prepared quantum states.
In particular, for the transmitter mode, the main advantages are the ability to operate in real time directly on the \gls{cvqkd} signals exchanged between the parties, and the frequency-resolved measurement capabilities, which are particularly useful when analyzing the signal exchanged between the transmitter and receiver during a key distillation session.
Indeed, along with the quantum states, classical strong signals are frequency multiplexed for digital signal processing.
In addition, by probing the quantum states prepared by the transmitter before they are sent through the quantum channel, the excess noise introduced by the latter can be estimated and corrected to improve the system’s \gls{skr}.
This can be done with a feedback control loop that tracks the symbols’ \gls{evm}, the same parameter used in classical communications but adapted to account for quantum effects, before sending them into the quantum channel.
Furthermore, if the \gls{awgn} hypothesis is not respected (see Sec.~\ref{sec:evm} for further details), the \gls{evm} gives more information regarding the quality of the modulated signal compared to the preparation excess noise alone.
Finally, when configured as a transmitter, the coherent receiver can also function as \gls{qrng}.
To this end, we implement the source-device-independent \gls{qrng} protocol of Ref.~\cite{Avesani2018}, which ensures secure randomness without any assumption on the source.

\begin{figure*}[t]
    \centering
    \includegraphics[width=1.\linewidth]{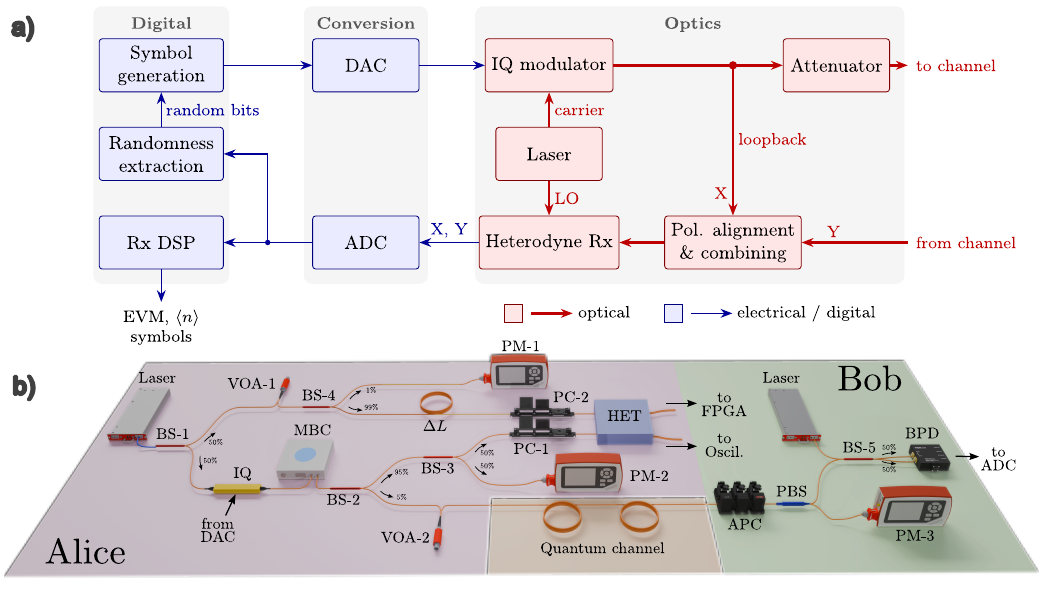}
    \caption{\textbf{a)} Functional diagram of the self-monitoring transceiver. A single laser serves as both the transmitter carrier and the \gls{lo} of a dual-polarization heterodyne receiver, with the internal loop-back and the quantum channel sharing orthogonal polarizations. The digitized outputs are processed twice: the symbols, the EVM and the mean photon number are recovered with the \gls{dsp}, and the randomness extraction produces the random bits that drive the symbol generation.
    \textbf{b)} Scheme of the experimental setup.
    At the transmitter (Alice), a CW laser (NKT Koheras Basix X15) emitting \SI{10}{\milli\watt} at \SI{1550}{\nano\meter} (ITU channel C34) is split by a balanced \gls{bs} (BS-1).
    One half (lower path) prepares the quantum states sent to the receiver (Bob).
    The other half serves as the \gls{lo} of a \gls{cots} dual-polarization phase-diverse heterodyne receiver, which acts as a \gls{qrng} and measures the \gls{evm} and mean photon number of the prepared states.
    The receiver is calibrated with BS-4, PM-1 and VOA-1.
    Before reaching the \gls{lo} port, an optical delay line $\Delta L$ matches the signal path length to minimize phase instabilities, and a \gls{pc} (PC-2) maximizes coupling into the polarization-sensitive \gls{lo} input.
    The quantum states are generated with a single-polarization IQ modulator (Exail MIXQER-LN-30) driven by a \SI{2}{\giga\sample\per\second} \gls{dac} (Teledyne SDR14 Tx, \SI{1}{\volt} maximum peak-to-peak).
    To stabilize the IQ working point, a portion of the modulated light is tapped and monitored by a \gls{mbc} (Exail).
    Then, a 95:5 \gls{bs} (BS-2) splits the IQ light.
    The \SI{5}{\percent} branch carries the \gls{qkd} signal and is attenuated by a further \SI{10}{\dB} (VOA-2) to reach the target mean photon number before entering the quantum channel.
    The \SI{95}{\percent} branch is used for monitoring.
    A 50:50 \gls{bs} (BS-3) splits it so that the estimation methods of Sec.~\ref{sec:photon_number} can be compared: one output goes to a power meter (PM-2), the other through a \gls{pc} (PC-1) to the coherent receiver.
    The quantum channel consists of two \SI{10}{\kilo\meter} fiber spools with a total attenuation of \SI{5.5}{\dB}, including connectors.
    On Bob's side, an RF heterodyne receiver built from discrete \gls{cots} fiber components detects the incoming states.
    A 50:50 \gls{bs} mixes them with a strong \SI{1550}{\nano\meter} CW \gls{lo} (NKT Koheras Basix X15), and a \gls{bpd} (Thorlabs PDB480C-AC) detects the resulting beat signal.
    A \gls{pbs} and an automatic \gls{pc} (APC, Thorlabs MPC320) keep the \gls{lo} polarization matched to the signal to maximize interference.
    The \gls{bpd} output is digitized by a Teledyne ADQ32 \gls{adc} (\SI{2.5}{\giga\sample\per\second}, \SI{1.25}{\giga\hertz} bandwidth) and processed digitally.}
    \label{fig:setup}
\end{figure*}

Fig.~\ref {fig:setup} presents the self-monitoring transceiver architecture and the experimental scheme implemented.
The transmitter, Alice, is shown in Fig.~\ref{fig:setup}.b. 
It uses a \SI{1550}{\nano\meter} laser, split into two paths by a 50:50 beam splitter (BS-1), with the upper one used as a \gls{lo} for the transmitter's coherent detection, while the lower branch generates the quantum state for \gls{cvqkd} through an IQ modulator.
After modulation, the quantum signal is split by a 95:5 beam splitter (BS-2).
The \SI{5}{\percent} output is attenuated by VOA-2 and transmitted through the channel, whereas the \SI{95}{\percent} branch is further divided by a 50:50 beam splitter (BS-3).
One output of BS-3 is directed to PM-2 and serves as a reference mean-photon-number monitoring arm, while the other provides the signal input to Alice's coherent detection system.
The latter is a dual-polarization phase-diverse heterodyne receiver where one polarization is used for random number generation, while the other monitors the quantum signal sent through the quantum channel to estimate the mean-photon number and \gls{evm} (see Sec.~\ref{ssec:mean_phot_estim} and~\ref{sec:evm}).
This is because we adopt different acquisition methods.
For photon-number and \gls{evm}, it was required to acquire and store the signal traces while maintaining synchronization with the quantum state emitter for offline post-processing and data analysis.
To this end, an oscilloscope was the easier choice.
For randomness generation, a more on-demand solution, such as a \gls{fpga}, was better suited.
Nevertheless, we remark that nothing prevents integrating all functionalities on a single \gls{fpga} platform, eliminating the need for dual-polarization detection in favor of a single heterodyne receiver.
The \gls{cvqkd} receiver, Bob, includes, as shown in Fig.~\ref{fig:setup}.b, a polarization compensation stage (composed of an \gls{apc}, a \gls{pbs}, and a powermeter) to maximize interference between the quantum signals, and a \SI{1550}{\nano\meter} \gls{lo} before balanced photodetection.

To generate and process the \gls{cvqkd} signal, we use the \gls{dsp} from the open-source QOSST platform as described in~\cite{Pietri2024}.
The sent signal consists of displaced coherent states at a repetition rate of \SI{100}{\mega\baud}.
To improve performance, the quantum states are pulse-shaped using a \gls{srrc} filter with a roll-off factor $\beta$ of $0.3$, and frequency-shifted by \SI{400}{\mega\hertz} from DC to avoid low-frequency technical noise.
To ensure time synchronization between the transmitter and the receiver, a \gls{mls} is sent before the quantum signals.
In addition, two pilot tones at \SI{500}{\mega\hertz} and \SI{520}{\mega\hertz} are frequency-multiplexed with the quantum signal for clock recovery, carrier-frequency recovery, and carrier-phase tracking.
During post-processing, the \gls{dsp} first identifies the beginning of the quantum frame by detecting the \gls{mls} sequence. 
Next, it recovers the clock using the frequency difference between the receiver pilots and the theoretical frequency at which they were modulated.
Once the quantum sequence is identified and isolated, the full frame of symbols is split into sub-frames to minimize the effects of beat frequency variations during processing.
Then, base-band frequency shifting and a \gls{srrc} filter (the same as for the transmitter) are applied to each sub-frame before down-sampling the signal to recover the useful symbols. 
The final step consists of correcting the phase shift for each sub-frame using the phase reference of the first pilot sent.
The same \gls{dsp} steps are also applied to both electronic and shot-noise, except for a specific method used to calculate the mean photon number, which requires only \gls{srrc} filtering (no phase-tracking and down-sampling).
Finally, the processed data is used to estimate the mean photon number and \gls{evm} of the transmitter’s emitted states, as well as the performance of the \gls{cvqkd} system reached over a \SI{20}{\kilo\meter} fiber link, quantified by the excess noise obtained on Bob's side and the \gls{skr}.
\subsection{QRNG Source}\label{ssec:qrng_source}
Using a heterodyne receiver at Alice’s side allows for the implementation of a \gls{qrng} that can extract genuine randomness regardless of the measured quantum states, even if the source of those states is entirely controlled by an attacker.
This source-device-independent protocol, introduced by Avesani \emph{et al.} in~\cite{Avesani2018}, leverages the \gls{povm} structure of the heterodyne measurement, $\hat{\Pi}_A=\ketbra{\alpha}/\pi$, applied to an unknown input quantum state, $\hat{\tau}_A$, to bound the number of truly random bits that can be extracted over $n$ runs of the protocol as: 
\begin{equation}
\begin{split}
    H_{\rm min}^{(n)} \left( X\vert E \right) &\geq -\log_2 \max_{\{\hat{\Pi}_A, \tau_A^{(n)}\}} \Tr[ \left( \bigotimes_n \hat{\Pi}_A\,\right) \hat{\tau}_A^{(n)}] \\
    &\geq -n\log_2\, \dfrac{\delta_x \delta_p}{\pi}\, ,
\end{split}
\end{equation}
where $\delta_{x, p}$ is the discretization of $\hat{\Pi}_A$ due to the presence of the \gls{adc}.

To ensure security, the \gls{qrng} protocol requires characterizing the receiver, which translates into estimating its \gls{povm} resolution $\delta_{x,p}$.
This calibration procedure is described in Appendix~\ref{appendix:heterodyne_characterization}.
After calibration, random numbers can be distilled from the raw heterodyne measurements.
For this purpose, the data sampled by the \gls{fpga}'s \gls{adc} is accumulated to form a vector ($6\, 960\, 000$ $14$-bit samples, each embedded into a $16$-bit data-type), which is subsequently hashed with the multiply-shift 2-universal hashing algorithm~\cite{Yan2020} to ensure uniformity of the generated numbers while removing the side-information of an attacker.
Although privacy amplification should be handled by an \gls{fpga} for high-performance real-time operations required by deployable \gls{cvqkd} systems, a software-based approach facilitates the integration of a \gls{qrng} within the QOSST software framework used to coordinate the \gls{cvqkd} data exchange between the transmitter and the receiver~\cite{Pietri2024} and, at the current stage, is more than adequate for the proof-of-principle presented in this work.
\subsection{Real-time photon number estimation}\label{ssec:mean_phot_estim}
For \gls{cvqkd}, estimating the mean photon-number per symbol $\bar{n}$ injected by the transmitter into the quantum channel is crucial for the security of the protocol, as Alice's variance $V_A = 2 \bar{n}$ is required to bound Eve's information and compute the \gls{skr}.
A reliable estimate of $\bar n$ must be obtained by directly measuring the quantum signals used for \gls{qkd} purposes.

A simple direct optical power measurement can be used to estimate $\bar n$, but this can be challenging when the signals are shifted in frequency and frequency-multiplexed with classical references necessary for \gls{dsp}.
Other methods include back-to-back measurements (calibrating $\bar{n}$ with Bob) or pre-calibration of the transmitter. 
The first method is clearly not practical in a real-world deployed scenario, while the second does not account for transmitter variations, such as laser optical power, temperature, and IQ modulator lock.

Here we propose a real-time photon number estimation based on the use of the phase-diverse heterodyne receiver. Our method, providing direct access to the entire quantum phase-space,  allows the isolation of the quantum contribution, similarly to the \gls{dsp} techniques at Bob's side.
It is also worth noting that real-time monitoring of the mean photon number emitted by the transmitter provides a means to detect and compensate for potential power drifts.
The value of $\bar{n}$ is estimated either by measuring the quadratures' variances, referred to as the quantum tomography estimator later in the text, or from the signal's power spectral density, referred to as the spectral density estimator.
Both of these methods will be compared to each other and to the power measurement method. The three methods are described below.

\subsubsection{Power based estimator}
\label{sec:power_estimator}
The standard procedure commonly adopted to estimate $\bar n$ relies on a direct power measurement to infer the mean number of photons injected into the quantum channel:
\begin{equation}
   \bar{n} = \kappa \frac{P - P_0}{R  \frac{hc}{\lambda}} \,  ,
   \label{eq:n_direct_pwr}
\end{equation}
with $P$ and $P_0$ the optical power measured by the powermeter of, respectively, the quantum signal and background noise, while $R$, $h$, $c$, $\lambda$, and $\kappa$ are, respectively, the \gls{cvqkd} symbol rate, Planck's constant, the speed of light in vacuum, the quantum signal wavelength and the conversion factor between the powermeter read and the power injected into the quantum channel.
Although this is a reliable technique that can be implemented in real-time using a fast photodiode, it still faces several challenges when put into practice for \gls{cvqkd} applications.
The main issue is its inability to distinguish the quantum signal from the strong classical pilot tones used for \gls{dsp}.
When the quantum and pilot signals are generated separately and combined afterwards, measuring $P$ is straightforward.
However, when all signals are generated simultaneously from the same modulator, as in our case, the estimation becomes more challenging.
A solution is to measure the pilot power in advance and assume that it stays constant over time, with occasional recalibration if needed.
However, this approach is sensitive to fluctuations in pilot intensity caused by hardware and control signals. 
Since the quantum signal contains only a few photons per symbol and is much weaker than the pilots, even small variations in pilot power can significantly affect the estimated $\bar{n}$, and thus the \gls{skr}.

In our experiments, direct power measurement is implemented with a standard powermeter monitor.
To obtain $\bar{n}$ of the quantum signal with direct detection, we use the procedure detailed in Piétri \textit{et al.}~\cite{Pietri2024}.
Immediately after exchanging a \gls{cvqkd} frame for parameter estimation, we send a long enough sequence of quantum signals (equivalent to $20$ \gls{cvqkd} frames with no pilots) so that the powermeter reading gives a statistically meaningful average that can be used to determine $\bar{n}$ via Eq.~(\ref{eq:n_direct_pwr}).
The procedure, as we implemented it, is not real-time, and we assume that the emitter conditions do not vary during the time required to exchange the \gls{cvqkd} frame and the quantum signals for $\bar{n}$ estimation, which is why we keep the time interval between them as short as possible (time of reloading and reconfiguring the \gls{dac}).

\subsubsection{Quantum tomography estimator}\label{ssec:qt_estimator}
To measure the mean photon number with a heterodyne receiver, we used quantum state tomography techniques.
Before applying these methods, the collected data was pre-processed to compensate for phase drifts (based on pilot information), frequency baseband shift, low-pass filtering with a \gls{srrc} matched filter to remove the pilot tones from the quantum signal, and down-sampling.
After such steps, we obtain the sequence of quantum symbols emitted by the transmitter, from which we calculate the mean photon number $\bar{n}$.

Since a phase-diverse heterodyne receiver samples the Husimi Q-function, $\bar{n}$ can be computed (with the convention $\hbar=2$) as:
\begin{equation}
    \begin{split}
        \bar{n} &= \iint_{-\infty}^{+\infty} \mathrm{d}x\mathrm{d}p\, \left( \dfrac{x^2}{4}+\dfrac{p^2}{4}-1 \right)\, Q\left( x,p \right) \\
        &= \dfrac{\sigma_x^2 + \mu_x^2}{4} + \dfrac{\sigma_p^2 + \mu_p^2}{4} - 1\, ,
    \end{split}
\end{equation}
where $\mu_{x,p}$ and $\sigma_{x,p}^2$ are the mean and variance of the measured orthogonal quadratures $x, p$.
However, practical phase-diverse heterodyne receivers also introduce classical noise into the quadrature measurements, for example, the electronic noise from the RF amplifiers.
This noise is assumed to be a zero-mean Gaussian process independent with the quantum measurements.
Therefore, to estimate $\bar{n}$ from such noisy measurements $\tilde{x}$ and $\tilde{p}$, the contribution of the classical noise must be removed, hence:
\begin{equation}
    \bar{n} = \dfrac{\sigma_{\tilde{x}}^2 + \mu_{\tilde{x}}^2}{4} + \dfrac{\sigma_{\tilde{p}}^2 + \mu_{\tilde{p}}^2}{4} - 1 - \dfrac{\sigma_{x,n}^2 + \sigma_{p,n}^2}{4}\, ,
    \label{eq:versatile_mean_photon_number_exp}
\end{equation}
where $\sigma_{(x,p),n}^2$ are the variances of the zero-mean random process associated with the classical noise coupled with the phase-diverse heterodyne measurements, and $\mu_{\tilde{x},\tilde{p}}$ and $\sigma_{\tilde{x}, \tilde{p}}^2$ are the mean and variance of the noise quadratures.
It is worth noting that each quadrature variance due to the quantum signal only is $\sigma_{x,p}^2 = \sigma_{\tilde{x},\tilde{p}}^2 - \sigma_{(x,p),n}^2$.
At the same time, their averages are $\mu_{\tilde{x},\tilde{p}} = \mu_{x,p}$, since we are assuming the classical noise is a zero-mean Gaussian random process independent of the quadrature measurement.
Moreover, the $\sigma_{\tilde{x},\tilde{p}}^2$ can be directly obtained with a variance estimator from the quantum symbols after the pre-processing DSP and \gls{snu} conversion.
The values of $\sigma_{(x,p), n}^2$ and the \gls{snu} conversion factor are in turn calculated by taking into account the coherent-states-discrete-constellation modulation, a shot-noise measurement performed right after sending each quantum frame, and an electronic noise measurement, done with the phase-diverse heterodyne receiver’s \gls{lo} turned off, taken once before starting the batch of experiments (for more details see Appendix~\ref{appendix:avg_pht}).

\subsubsection{Spectral density estimator}\label{ssec:sde_estimator}
Another approach we use to estimate the mean photon number operates directly on the quantum signals before the \gls{dsp} processing stack by applying the tomographic techniques in the pulsed‑regime domain.
Like in the previous procedure (and with the same $\hbar$ convention), $\bar{n}$ is given by Eq.~(\ref{eq:versatile_mean_photon_number_exp}); however, the $(x, p)$-quadrature variances can be computed as:
\begin{equation}
    \sigma_{x,p}^2= \int_{\mathcal{B}} \mathrm{d}f\, S_\rho\left( f \right), 
\end{equation}
where $S_\rho\left( f \right)$ is the \gls{psd} of the quantum signals, and $\mathcal{B}$ the frequency band $[f_c - B/2, f_c+B/2]$ corresponding to the region spanned by the quantum symbols (in our case $f_c = \SI{400}{\mega\hertz}$ and $B = \SI{130}{\mega\hertz}$).
Similarly to the tomography method, if we assume that the quantum signal is uncorrelated with the mixed classical noise, then $S_\rho \left( f \right)$ can be obtained as $S_{\rho, m} \left( f \right) - S_{V_{n}} \left( f \right)$, where $S \left( f \right)_{\rho, m}$ and $S_{V_n} \left( f \right)$ are the measured phase-diverse heterodyne signals and classical background noise \gls{psd}, respectively.
Finally, we rescale the quantities computed above in \gls{snu} units by:
\begin{equation}
    k_{\rm SNU} = \dfrac{1}{4}\int_Q \mathrm{d}f\, S_{\ket{0}, m} \left( f \right) - S_{V_n} \left( f \right)\, ,
\end{equation}
where $S_{\ket{0}, m} (f)$ is the \gls{psd} measured when injecting the vacuum state into the phase-diverse heterodyne input, to finally compute the $\bar{n}$ parameter.

\subsection{Error-vector-magnitude and real-time \gls{cvqkd} feedback}
\label{sec:evm}
The \glsxtrfull{evm} is a standard quality measure of both the modulation and demodulation of a signal in classical optical coherent communications.
It measures the difference between the ideal (reference) signal and the actual transmitted signal at each symbol point in a constellation diagram.
For an exchange of $N$ symbols with measurement results $\left\{\tilde{\alpha}_l \right\}_{l\in \left\{ 1 \dots N \right\}}$ and the corresponding ideal modulation points $\{\alpha_l^{\text{ideal}}\}_{l\in\{1\ldots N\}}$, it is defined as:
\begin{equation}
\evm = \sqrt{ \frac{\frac{1}{N}\sum_{l=1}^{N}|\tilde{\alpha}_{l} -\sqrt{\eta}\alpha_l^{\text{ideal}}|^2}{\frac{1}{M}\sum_{k=1}^M |\alpha_k|^2}}\,,
\label{eq:evm_classical}
\end{equation}
where the denominator is the average power of the $M$ points $\left\{\alpha_k\right\}$ of the constellation.
In classical communications, the \gls{evm} has to remain below a certain threshold to ensure that error correction codes can operate~\cite{schmogrow2011error}.
Moreover, for different modulation formats, the density of points increases with the size of the modulation at high SNR~\cite{mahmoud2009error, shafik2006error}, and therefore, the \gls{evm} threshold decreases.
To fit this requirement, technical specifications, such as 3GPP~\cite{3GPP}, provide a maximum \gls{evm} value allowed for different kinds of modulation: the thresholds for QPSK, 16QAM, 64QAM, and 256QAM are 17.5\%, 12.5\%, 8\%, and 3.5\%, respectively.

In \gls{cvqkd}, the standard definition of \gls{evm} and its specifications cannot be applied directly.
The classical definition assumes a high \gls{snr}, where the error vector reflects the imperfections of the transmitter and the channel.
In \gls{cvqkd}, the signal is at the level of the shot noise, and the error vector is dominated by the shot noise and the electronic noise of the detection, which would induce a non-zero \gls{evm} even for an ideal state preparation, thus making this metric unfaithful to the reality of the signal sent.
Yet, an accurate estimation of the preparation noise in \gls{cvqkd} makes it possible to assess its impact on the final excess noise measured at the receiver's side, and correcting it can improve the final \gls{qkd} performance of the protocol by mitigating imperfect modulation effects.
Furthermore, to the best of our knowledge, no \gls{cvqkd} transmitter has been designed to perform a direct measurement of the signal at its output, and preparation noise and imperfections are therefore usually included in the final excess noise measured at the receiver's side.

For these reasons, we propose the following definition of the \gls{evm} in the quantum regime:
\begin{equation}
\evm_Q = \sqrt{\frac{\frac{1}{N}\sum_{l}|\tilde{\alpha}_{l} -\sqrt{\eta_{\rm IQ}}\alpha_l^{\text{ideal}}|^2 - 1 - V_{el}^P}{\bar{n}}}\,.
\label{eq:evm}
\end{equation}
Compared with Eq.~\eqref{eq:evm_classical}, the shot noise and the electronic noise $V_{el}^P$ are subtracted from the mean squared error vector, and the average power of the constellation is replaced by the mean photon number $\bar{n}$ of the modulation, which also applies to a continuous Gaussian modulation.
$\evm_Q$ therefore only measures the noise added in excess of the quantum and detection noise, relative to the signal.
The complete theoretical framework for the \gls{evm} computation as well as its standard definition can be found in Appendix~\ref{appendix:evm}.

\begin{figure*}
    \centering
    \includegraphics[width=0.7\textwidth]{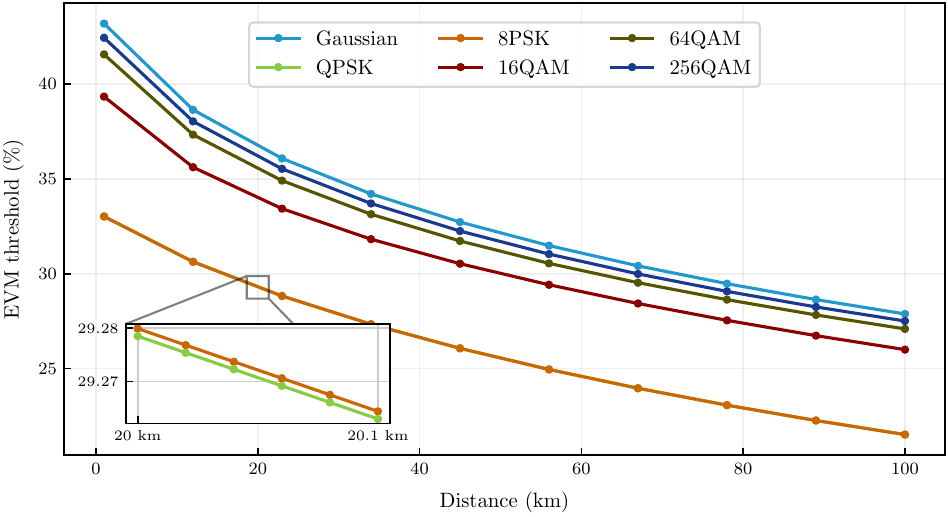}
    \caption{\gls{evm} threshold evolution with communication distance for several modulation types assuming a loss of 0.2 dB/km. Each maximal \gls{evm} value is computed at a specific distance by optimizing $V_A$ and by considering the maximal excess noise tolerable for this set of parameters. The zoom shows the threshold values for QPSK and 8PSK that are almost overlaping but not completely equal.}
    \label{fig:evm_threshold}
\end{figure*}

With this definition, it is possible to redefine \gls{evm} thresholds for the different modulation types by evaluating the maximal tolerable excess noise measured to have a non-zero secret key generation rate. The evolution of the maximal \gls{evm} threshold as a function of the communication distance in optical fiber is given in Fig.~\ref{fig:evm_threshold}.
The threshold is always greater than zero for any modulation because $V_A$ is constantly optimized for each distance. The maximal \gls{evm} at 100~km for Gaussian, QPSK, 8PSK, 16QAM, 64QAM, 256QAM is, respectively, 27.9\%, 21.56\%, 21.56\%, 26.0\%, 27.1\%, and 27.5\%.

\begin{figure*}[t]
    \centering
    \includegraphics[width=0.8\linewidth]{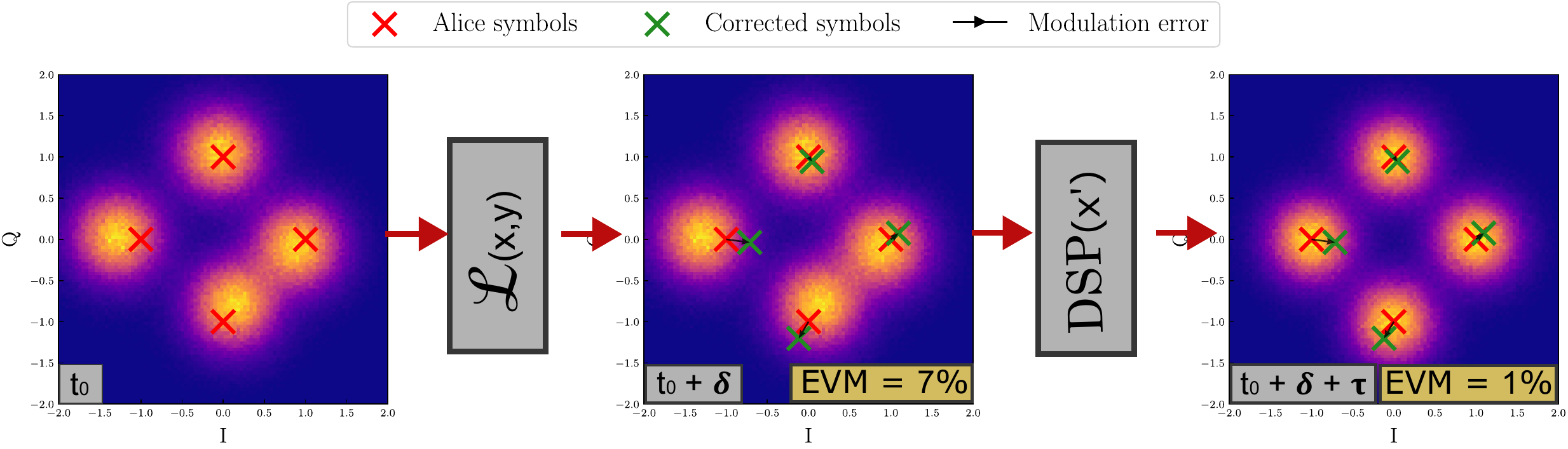}
    \caption{Simulated correction loop based on an \gls{evm} feedback for a QPSK modulation. The initial digital modulation sent to the IQ modulator at $t_0$ is represented with red crosses on the heatmap of the measured thermal states. After passing through a correction loop $\mathcal{L}$, new digital modulation points pictured as green crosses are returned after the processing at $t_0 + \delta$. Finally, the signal generation \gls{dsp} is applied again on the corrected digital input points at $t_0 + \delta + \tau$, thus mitigating the modulation errors and decreasing the \gls{evm} from 7\% to 1\%.}
    \label{fig:qam_heatmap}
\end{figure*}

The computation of the \gls{evm} itself is rather simple. After having calibrated the monitoring efficiencies, it is only required to perform Bob's \gls{dsp} on the transmitted signal obtained by the coherent detection inside the self-monitoring transceiver, before computing the \gls{evm}.
Therefore, in a real-time exchange, it would be possible to compensate for systematic errors in the applied modulation with an active feedback based on the measured signal.
Since all the gathered information is inside the transceiver, this would not affect the security of the protocol and would have a key impact on mitigating the preparation excess noise.
A simulated scheme of a feedback correction loop based on the \gls{evm} is pictured in Fig.~\ref{fig:qam_heatmap}. The correction is made on the digital symbols by displacing the constellation so that the \gls{evm} is minimal.
In the case where the real-time correction loop cannot be implemented, another option can also be to trust the noise added by the hardware in the preparation process.
At the security level, trusting such noise would require an exact measurement of the photon number, the calibration of the transceiver, and of the measurement performed inside the transceiver during the \gls{cvqkd} exchange.

It is important to note that a light-injection attack would likely jeopardize this preparation excess noise estimation technique if successful, thus potentially opening the way to new side-channel attacks.
While a detailed analysis is out the scope of the present work, the idea would be for Eve to inject light into Alice's output port in such a way that the measured preparation noise is higher. This would result in trusting more noise than there actually is.
Nevertheless, with the already existing counter-measures available to avoid unwanted light entering the transceiver (optical isolators, wavelength filters, monitoring detectors, etc.), being able to remove the contribution of this preparation excess noise from the final excess noise measured at the receiver's side could increase the \gls{qkd} performance. This would be particularly the case at low \gls{snr} where the system sensitivity to any source of noise becomes critical.
We present the full theoretical model for the key rate computation when trusting this preparation excess noise for Gaussian modulation in Appendix~\ref{appendix:trusted}.

\section{RESULTS}
\label{sec:results}
We performed several series of acquisitions over a \SI{20}{\kilo\meter} fiber spool between Alice and Bob, as pictured in Fig.~\ref{fig:setup}.
All digital operations for \gls{cvqkd} are performed using the QOSST open source software~\cite{Pietri2024}.
For each series of acquisitions, an optimization of the modulation variance, and of the pilot power is done to maximize the output key rate for a given scenario~\cite{Pietri2024}.

\subsection{QRNG source}
The \gls{qrng} implements the heterodyne‑POVM protocol of Avesani \textit{et al.}~\cite{Avesani2018} using one of the two optical heterodynes provided by the dual‑polarization \gls{cots} receiver.
As discussed in Section~\ref{ssec:qrng_source}, this choice separates randomness generation from the other heterodyne‑based tasks of the \gls{cvqkd} system, simplifying the experimental implementation.
Following the calibration of the \gls{qrng} heterodyne, the device's phase‑space resolution $\delta_{x,p}$ was estimated to be $\sim\nobreak\SI{0.005}{\sqrt{\snu}}$ for both quadratures at a local oscillator power of \SI{7.88}{\milli\watt}.
These values were obtained using the procedure briefly described in Appendix~\ref{appendix:qrng_calibration}.
From the values of $\delta_{x,p}$, we then estimate the protocol's quantum conditional min-entropy, i.e. the amount of extractable truly random bits, obtaining a value of:
\begin{equation}
    H_{\rm min} \left( X\vert E \right) \approx 16.37\, {\rm bit}\,  .
\end{equation}
This implies that almost $17$ bits out of $28$ raw bits ($14$ per \gls{adc} quadrature) can be used for secure generation of true randomness.
Considering that the \gls{adc} of the \gls{fpga} adopted to digitize the QRNG heterodyne signals has a sample-rate $R_{\rm samp}$ of \SI{2}{GSa/\second}, the QRNG achievable generation rate is:
\begin{equation}
    R_{\rm gen} = R_{\rm samp} \cdot H_{\rm min}\left( X\vert E \right) \approx 32.74\, \si{\giga bit/\second}\, .
\end{equation}
After acquisition, the FPGA streams the heterodyne measurements acquired by its \gls{adc} to a computer for post‑processing.
This accounts for privacy amplification and biasing to generate the required distributions for both Gaussian and discrete‑modulation protocols.
Discrete modulation only requires grouping a suitable number of bits depending on the constellation dimension.
For the Gaussian case, we applied the Box–Muller transform to obtain the samples with the desired variance.
It is worth noting that, with the system repetition rate of \SI{100}{\mega\baud} and the transmitter’s \gls{dac} resolution of $14$ bits, the theoretical randomness required is \SI{2.8}{\giga bit/\second} when using Gaussian modulation.
 This value is well within the capabilities of the \gls{qrng} we have implemented, and, in fact, the current capabilities would allow us to reach a base repetition rate of \SI{1}{\giga\baud}.

\subsection{Photon number estimation}\label{sec:photon_number}
We now present and compare the mean-photon-number estimates obtained using the methods described in Sec.~\ref{ssec:mean_phot_estim}.
These estimates were derived from 150 \gls{cvqkd} exchanges using Gaussian modulation, each lasting \SI{10}{\milli\second}.
For all methods, the mean photon number injected into the quantum channel was obtained by calibrating the conversion factor between the corresponding output arm of BS-3 and the \SI{5}{\percent} arm of BS-2 (a task done by measuring the optical power at both locations with powermeters).
Yet, while the conversion factor from the power-based estimator does not suffer from any additional efficiency to take into account, the heterodyne measurements add another layer of static losses that have to be accounted for, for a precise estimation of $\bar{n}$ sent by the \gls{cvqkd} transceiver.

\begin{figure*}
    \centering
    \includegraphics[width=0.8\textwidth]{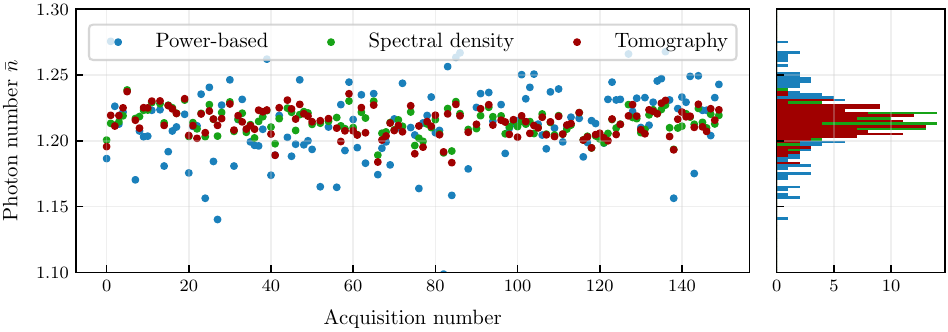}
    \caption{Photon number estimation with the three different estimators. $150$ \gls{cvqkd} exchanges using Gaussian modulation were performed with each method. The photon number obtained with the tomography and spectral density estimators has been rescaled to account for mode-matching and processing losses compared to the power-based estimator.}
    \label{fig:baseline}
\end{figure*}

The average photon number obtained for each technique is $\bar{n}_{PB} = 1.214 \pm 0.029$ for the power-based, $\bar{n}_T=1.084 \pm 0.009$ for the tomography, and $\bar{n}_{SD}=1.089 \pm 0.008$ for the spectral density estimator.
We observe that the coherent-detection-based procedures, which are mutually compatible, yield a photon-number estimate on average almost \SI{10}{\percent} smaller than the power-based method.
We believe this is mainly due to the \gls{dsp} of the heterodyne measurements and detection mode-matching losses, since calculating $\bar{n}$ with coherent detection requires extra \gls{dsp} steps during post-processing, which can introduce the said losses if not handled carefully.
Nevertheless, since the powermeter gives a direct measurement of the power received without supplementary steps, we can use its average n as a reference to recalibrate he average coherent receiver measurement, experimentally accounting for the additional losses we mentioned above
In Fig.~\ref{fig:baseline}, we report the estimated $\bar{n}$ for each acquisition (with the phase-diverse heterodyne methods rescaled according to what is said above).
From the plot, we have the photon number estimated by the power-based method fluctuates with a relative standard deviation of \SI{2.4}{\percent}, against \SI{0.87}{\percent} for the tomography and \SI{0.75}{\percent} for the spectral density, thus showing a clear gain in the precision of the estimation.
As we can see, the power-based technique fluctuates considerably more than the other methods, mainly due to imprecise power measurements at the tens of \SI{}{\nano\watt} level.

\subsection{Error Vector Magnitude}
\begin{figure*}
    \centering
    \includegraphics[width=0.8\textwidth]{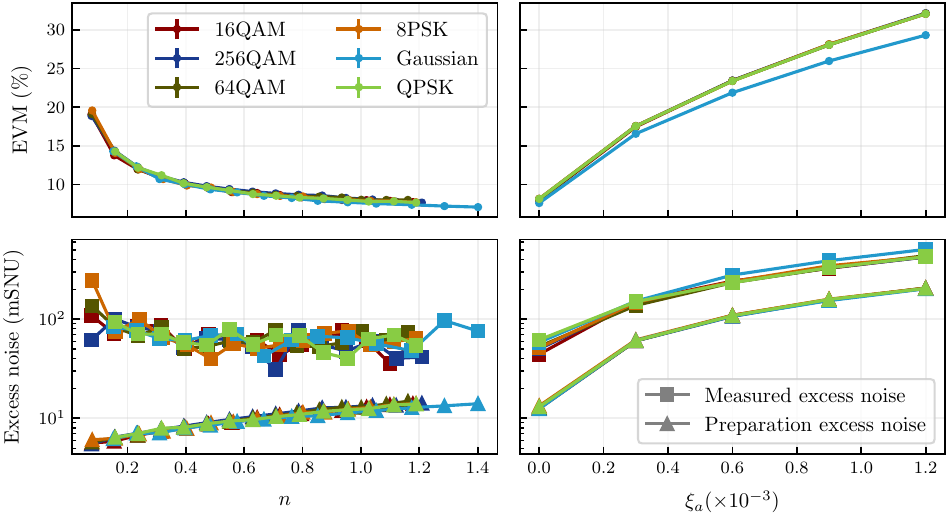}
    \caption{EVM (top) and excess noise (bottom) for the six modulation formats. Left: as a function of the photon number $n$. Right: as a function of the artificial excess noise $\xi_a$ at $n \approx 1$. $\xi_a$ is given in digital units and does not correspond directly to a value in SNU. Squares show the excess noise measured by Bob and referred to the channel input, and triangles show the preparation excess noise measured at Alice's output.}
    \label{fig:evm_results}
\end{figure*}

As discussed in Sec.~\ref{sec:evm}, we consider that all noise contributions (shot noise, electronic noise and excess noise) are modeled as \gls{awgn}.
Under this approximation, the \gls{evm} can be obtained by computing the preparation excess noise and the mean photon number of the transmitted quantum states.
To characterize the \gls{evm} behavior across all modulations considered, namely Gaussian, QPSK, 8-PSK, 16-QAM, 64-QAM, and 256-QAM, we collected several datasets under two distinct operating conditions. 
First, we investigated the \gls{evm} dependence on $\bar{n}$ for each modulation format.
Second, we evaluated how preparation excess noise evolves with the \gls{evm} by numerically adding artificial excess noise (modeled as a Gaussian random process with variance $\xi_a$) to the initial modulation.
The resulting \gls{evm} trends, as well as the evolution of the measured excess and preparation excess noise, are presented in Fig.~\ref{fig:evm_results}.
The observed \gls{evm} behavior matches the quadratic dependence expected for all modulations, and agrees with the trends described in previous classical \gls{evm} studies~\cite{mahmoud2009error, shafik2006error}.
The small discrepancies in the \gls{evm} that can be observed in Fig.~\ref{fig:evm_results} can be attributed to experimental variations between independent data acquisitions.
In addition, it must be mentioned that the measured excess noise should increase with $\bar{n}$, as usually seen in \gls{cvqkd}.
Yet, in Fig.~\ref{fig:evm_results}, we obtained a stable average excess noise for $\bar{n}$ values ranging from $0.4$ to $1.2$. 
We believe that in the very low photon-number regime, other source of noise can influence the system's excess noise when the incoming signal is too weak, leading to deviations from the expected behavior.

As expected from theory, the \gls{evm} grows as the square root of the total noise variance when artificial excess noise is added, and the measured excess noise increases linearly with it.
This suggests the transmitter responds linearly over the tested range and that the hardware imperfections contribute a constant offset, independent of the added noise.
By contrast, a deviation from this linear trend would reveal a defective or saturated component.
As a further observation, it is worth noting that, in such a controlled environment, the preparation excess noise due to hardware imperfections is relatively stable compared to the measured excess noise.

\begin{figure*}
    \centering
    \includegraphics[width=0.75\textwidth]{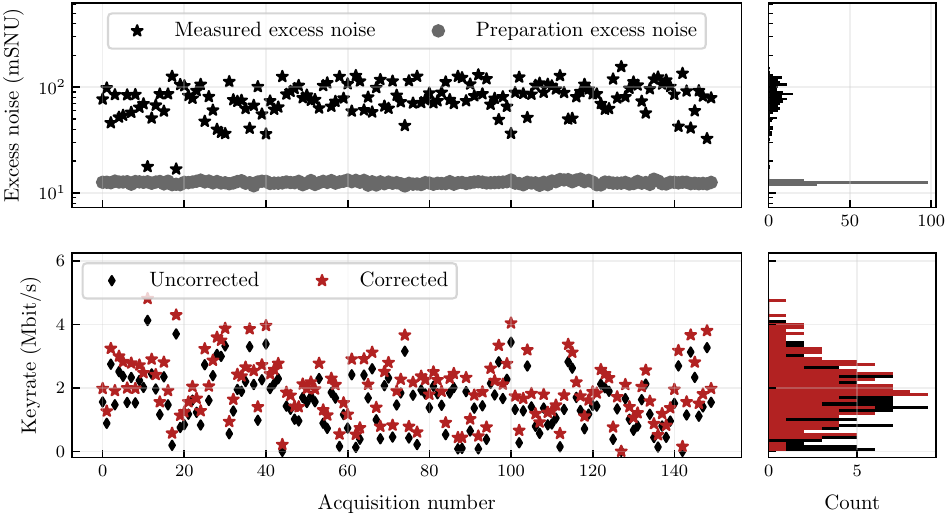}
    \caption{Excess noise and secret key rate for 150 \gls{cvqkd} acquisitions with Gaussian modulation over a \SI{20}{\kilo\meter} fiber link. Top: excess noise estimated by Bob and referred to the channel input, and preparation excess noise measured at Alice's output. Bottom: key rate with and without trusting the preparation excess noise. The panels on the right show the histogram of each quantity.}
    \label{fig:excess_noise}
\end{figure*}

Finally, Fig.~\ref{fig:excess_noise} shows the excess noise estimates along with the corresponding \gls{skr} obtained from $150$ Gaussian-modulated \gls{qkd} exchanges over a \SI{20}{\kilo\meter} fiber link.
Our results show that the average preparation excess noise for our system is $\xi_{prep} = 12.5 \pm 0.3$ \SI{}{\milli SNU} while the measured excess noise, referred to Alice's side, is $\xi_A = 82.7 \pm 25.9$ \SI{}{\milli SNU}.
Hence, the preparation excess noise accounts for \SI{15.2}{\percent} of the measured excess noise on average, corresponding to an average \gls{evm} of $8.1 \pm 0.1$\%.
Then, by correcting the estimated excess noise of the quantum channel, assuming that the noise added in the state preparation is trusted as described in the Appendix~\ref{appendix:trusted}, the average \gls{skr} improves by \SI{28}{\percent} on average, from $R = 1.549 \pm 0.876$ \SI{}{\mega bit/\second} to $R_{corr} = 1.982 \pm 0.934$ \SI{}{\mega bit/\second}.
This average \gls{skr} improvement reflects the key-rates spread at our operating point.
Since the correction adds a similar amount of key rate to every acquisition with positive \gls{skr}, about \SI{440}{\kilo bit/\second}, the gain in performance is smaller for acquisitions that already have a high key rate (about \SI{20}{\percent}) than for those whose key rate is close to zero (up to several hundred percent).
Our architecture therefore allows its preparation excess noise to be accounted for, removing, in our case, \SI{12.5}{\milli SNU} from the channel excess noise, which corresponds to an \gls{evm} of \SI{8.1}{\percent}.

\section{CONCLUSION}\label{sec:conclusion}
In this work, we presented a novel yet simple \gls{cots} \gls{cvqkd} transmitter architecture incorporating a phase-diverse heterodyne receiver for random number generation and real-time characterization of the emitted quantum states.
Specifically, the proposed approach enables tracking the mean photon number used to bound Eve's information and the quantification of the emitter preparation excess noise, whose estimation can be leveraged to improve \gls{cvqkd} performance.
Moreover, because the coherent receiver of choice has direct access to the phase space of the emitted quantum state, it can be adopted to evaluate the introduced quantum \gls{evm}, inspired from the classical definition, and that we proved to be equivalent to the preparation excess noise.
This provides a fast way to estimate the preparation excess noise while providing useful information about the quality of the modulated signal.
Furthermore, our design opens the possibility of employing a single \gls{cvqkd} device for both transmission and detection, allowing transceiver operations.
Indeed, the emitter possesses the required resources to perform also the detection operations.
However, a full transceiver architecture would require slight adaptations, such as optical switches to route the incoming signal to the detection instead of the monitoring tap.

Although the additional detection element in the transmitter can raise concerns for possible new side-channel attacks, enabled, for instance, by light injection, in particular when trusting the preparation excess noise, we believe that common countermeasures against well-known attacks will be sufficient to prevent such new attacks as well.
Another possible challenge associated with this new architecture is the real-time implementation and integration of the coherent receiver's acquisition and post-processing (including the \gls{qrng} and dedicated \gls{dsp} for noise estimation) within the protocol's current processing stack.
While a full real-time implementation was not achieved in this work, we believe that future progress, especially in reaching a real-time receiver for \gls{cvqkd}, is within the capabilities of current technology, and it will be explored in future work.
In general, this work paves the way towards the deployment of real-time, low-cost, self-monitoring, and high-performance \gls{cvqkd} systems in \gls{qkd} networks.
\section*{Authors contribution}
TL and TB contributed to this work equally.
Both worked on QRNG development, photon number estimation, \gls{evm} analysis, and experimental realization presented in this work. 
AR developed the theoretical background for the \gls{evm} and for the trusted preparation excess noise key rate computation as well as participating in the discussions about the \gls{evm} analysis.
YP proposed the versatile scheme and contributed to the project development, including the system design, experimental acquisitions, and data analysis.
GV, ED, PV, MA participated in crucial discussions that directly contributed to the improvement of the versatile transceiver architecture and data analysis.
\section*{Acknowledgements}
This work was partially supported by European Union’s Horizon Europe research and innovation program under the project Quantum Secure Networks Partnership (QSNP), grant agreement No 101114043. 
We also acknowledge the French national quantum initiative managed by Agence Nationale de la Recherche (ANR) EQUINE with the reference ANR-23-QUAC-0001, as well as the Agence de l'innovation de défense (AID) and the Digital Europe project QKISS.
Views and opinions expressed are however those of the authors only and do not necessarily reflect those of the European Union or European Commission-EU.
Neither the European Union nor the granting authority can be held responsible for them.
\bibliography{bibliography}

@article{Pietri2024,
  author = {Piétri, Yoann and Schiavon, Matteo and Marulanda Acosta, Valentina and Gouraud, Baptiste and Trigo Vidarte, Luis and Grangier, Philippe and Rhouni, Amine and Diamanti, Eleni},
  doi = {10.22331/q-2024-12-23-1575},
  journal = {Quantum},
  language = {english},
  month = {12},
  pages = {1575},
  publisher = {Verein zur Forderung des Open Access Publizierens in den Quantenwissenschaften},
  title = {QOSST: A Highly-Modular Open Source Platform for Experimental Continuous-Variable Quantum Key Distribution},
  url = {https://doi.org/10.22331/q-2024-12-23-1575},
  volume = {8},
  year = {2024},
}

@Article{Avesani2018,
    author={Avesani, Marco and Marangon, Davide G. and Vallone, Giuseppe and Villoresi, Paolo},
    title={Source-device-independent heterodyne-based quantum random number generator at 17 Gbps},
    journal={Nature Communications},
    year={2018},
    month={Dec},
    day={18},
    volume={9},
    number={1},
    pages={5365},
    issn={2041-1723},
    doi={10.1038/s41467-018-07585-0},
    url={https://doi.org/10.1038/s41467-018-07585-0}
}

@standard{3GPP,
  title        = "{5G NR; User Equipment (UE) radio transmission and reception}",
  organization = "{3rd Generation Partnership Project (3GPP) / ETSI}",
  type         = "{Technical Specification}",
  url          = "https://www.etsi.org/deliver/etsi_ts/138100_138199/13810101/18.09.00_60/ts_13810101v180900p.pdf"
}

@article{pi2023sub,
  title={Sub-Mbps key-rate continuous-variable quantum key distribution with local local oscillator over 100-km fiber},
  author={Pi, Yaodi and Wang, Heng and Pan, Yan and Shao, Yun and Li, Yang and Yang, Jie and Zhang, Yichen and Huang, Wei and Xu, Bingjie},
  journal={Optics Letters},
  volume={48},
  number={7},
  pages={1766--1769},
  year={2023},
  publisher={Optica Publishing Group}
}

@article{wang2025high,
  title={High-rate continuous-variable quantum key distribution over 100 km fiber with composable security},
  author={Wang, Heng and Li, Yang and Ye, Ting and Ma, Li and Pan, Yan and Wu, Mingze and Li, Junhui and Bian, Yiming and Shao, Yun and Pi, Yaodi and others},
  journal={Optica},
  volume={12},
  number={10},
  pages={1657--1667},
  year={2025},
  publisher={Optica Publishing Group}
}

@article{hajomer2024long,
  title={Long-distance continuous-variable quantum key distribution over 100-km fiber with local local oscillator},
  author={Hajomer, Adnan AE and Derkach, Ivan and Jain, Nitin and Chin, Hou-Man and Andersen, Ulrik L and Gehring, Tobias},
  journal={Science Advances},
  volume={10},
  number={1},
  pages={eadi9474},
  year={2024},
  publisher={American Association for the Advancement of Science}
}

@article{hajomer2025coexistence,
  title={Coexistence of continuous-variable quantum key distribution and classical data over 120-km fiber},
  author={Hajomer, Adnan AE and Derkach, Ivan and Usenko, Vladyslav C and Andersen, Ulrik L and Gehring, Tobias},
  journal={arXiv preprint arXiv:2502.17388},
  year={2025}
}

@article{zheng2025free,
  title={Free-space continuous-variable quantum key distribution under high background noise},
  author={Zheng, Xue-Tao and Zhang, Qi-Fa and Ling, Jie and Guo, Guang-Can and Han, Zheng-Fu},
  journal={npj Quantum Information},
  volume={11},
  number={1},
  pages={52},
  year={2025},
  publisher={Nature Publishing Group UK London}
}

@article{li2020free,
  title={Free space continuous-variable quantum key distribution with practical links},
  author={Li, Ming and Wang, Tianyi and Han, Jiawei and Yu, Zhongyuan and Cvijetic, Milorad and Ye, Han and Liu, Yumin},
  journal={Journal of the Optical Society of America B},
  volume={37},
  number={12},
  pages={3690--3697},
  year={2020},
  publisher={Optical Society of America}
}

@article{mahmoud2009error,
  title={Error vector magnitude to SNR conversion for nondata-aided receivers},
  author={Mahmoud, Hisham A and Arslan, Huseyin},
  journal={IEEE Transactions on wireless communications},
  volume={8},
  number={5},
  pages={2694--2704},
  year={2009},
  publisher={IEEE}
}

@inproceedings{shafik2006error,
  title={On the error vector magnitude as a performance metric and comparative analysis},
  author={Shafik, Rishad Ahmed and Rahman, Md Shahriar and Islam, AHM Razibul and Ashraf, Nabil Shovon},
  booktitle={2006 International Conference on Emerging Technologies},
  pages={27--31},
  year={2006},
  organization={IEEE}
}

@inproceedings{shafik_extended_2006,
	address = {Dhaka, Bangladesh},
	title = {On the {Extended} {Relationships} {Among} {EVM}, {BER} and {SNR} as {Performance} {Metrics}},
	copyright = {https://doi.org/10.15223/policy-029},
	isbn = {978-984-32-3814-6},
	url = {https://ieeexplore.ieee.org/document/4178493/},
	doi = {10.1109/ICECE.2006.355657},
	urldate = {2026-08-04},
	booktitle = {2006 International Conference on Electrical and Computer Engineering},
	publisher = {IEEE},
	author = {Shafik, Rishad Ahmed and Rahman, Md. Shahriar and Islam, Ahm Razibul},
	month = dec,
	year = {2006},
	pages = {408--411},
}

@article{schmogrow2011error,
  title={Error vector magnitude as a performance measure for advanced modulation formats},
  author={Schmogrow, Rene and Nebendahl, Bernd and Winter, Marcus and Josten, Arne and Hillerkuss, David and Koenig, Swen and Meyer, Joachim and Dreschmann, Michael and Huebner, Michael and Koos, Christian and others},
  journal={IEEE Photonics Technology Letters},
  volume={24},
  number={1},
  pages={61--63},
  year={2011},
  publisher={IEEE}
}

@article{usenko_trusted_2016,
	title = {Trusted {Noise} in {Continuous}-{Variable} {Quantum} {Key} {Distribution}: a {Threat} and a {Defense}},
	volume = {18},
	issn = {1099-4300},
	shorttitle = {Trusted {Noise} in {Continuous}-{Variable} {Quantum} {Key} {Distribution}},
	url = {http://arxiv.org/abs/1601.03105},
	doi = {10.3390/e18010020},
	language = {english},
	number = {1},
	urldate = {2026-02-12},
	journal = {Entropy},
	author = {Usenko, Vladyslav C. and Filip, Radim},
	month = jan,
	year = {2016},
	note = {arXiv:1601.03105 [quant-ph]},
	pages = {20},
}

@article{fossier_improvement_2008,
	title = {Improvement of continuous-variable quantum key distribution systems by using optical preamplifiers},
	copyright = {arXiv.org perpetual, non-exclusive license},
	url = {https://arxiv.org/abs/0812.4314},
	doi = {10.48550/ARXIV.0812.4314},
	urldate = {2026-04-03},
	publisher = {arXiv},
	author = {Fossier, Simon and Diamanti, Eleni and Debuisschert, Thierry and Tualle-Brouri, Rosa and Grangier, Philippe},
	year = {2008},
	note = {Version Number: 1},
}

@book{serafini_quantum_2021,
	address = {Boca Raton London New York},
	edition = {First issued in paperback},
	title = {Quantum continuous variables: a primer of theoretical methods},
	isbn = {978-1-4822-4634-6 978-0-367-87026-3},
	shorttitle = {Quantum continuous variables},
	language = {english},
	publisher = {CRC Press, Taylor \& Francis Group},
	author = {Serafini, Alessio},
	year = {2021},
}

@article{devetak_distillation_2005,
	title = {Distillation of secret key and entanglement from quantum states},
	volume = {461},
	copyright = {https://royalsociety.org/journals/ethics-policies/data-sharing-mining/},
	issn = {1364-5021, 1471-2946},
	url = {https://royalsocietypublishing.org/doi/10.1098/rspa.2004.1372},
	doi = {10.1098/rspa.2004.1372},
	language = {english},
	number = {2053},
	urldate = {2026-04-13},
	journal = {Proceedings of the Royal Society A: Mathematical, Physical and Engineering Sciences},
	author = {Devetak, Igor and Winter, Andreas},
	month = jan,
	year = {2005},
	pages = {207--235},
}

@article{Yan2020,
    author={Yan, Bingze and Li, Qiong and Mao, Haokun and Xue, Xiaofeng},
    journal={IEEE Photonics Journal}, 
    title={High-Speed Privacy Amplification Scheme Using GMP in Quantum Key Distribution}, 
    year={2020},
    volume={12},
    number={3},
    pages={1-13},
    doi={10.1109/JPHOT.2020.2987611}
}

@article{hassun_efffective_nodate,
	title = {Efffective {Evaluation} of {Link} {Quality} {Using} {Error} {Vector} {Magnitude} {Techniques}},
	language = {en},
	author = {Hassun, Roland and Flaherty, Michael and Matreci, Robert and Taylor, Mitch and Co, Hewlett-Packard},
}

@article{pereira_impact_2023,
	title = {Impact of transmitter imbalances on the security of continuous variables quantum key distribution},
	volume = {10},
	issn = {2662-4400, 2196-0763},
	url = {https://epjquantumtechnology.springeropen.com/articles/10.1140/epjqt/s40507-023-00176-z},
	doi = {10.1140/epjqt/s40507-023-00176-z},
	language = {en},
	number = {1},
	urldate = {2026-08-04},
	journal = {EPJ Quantum Technology},
	author = {Pereira, Daniel and Almeida, Margarida and Pinto, Armando N. and Silva, Nuno A.},
	month = dec,
	year = {2023},
	pages = {20},
}

@misc{sabatini2026,
      title={Multiplexing of Continuous-Variable and Discrete-Variable Quantum Key Distribution Systems over Fibered and Free-Space Channels}, 
      author={Mattia Sabatini and Edoardo Rossi and Matías R. Bolaños and Francesco Vedovato and Thomas Liege and Eleni Diamanti and Giuseppe Vallone and Paolo Villoresi and Yoann Piétri and Marco Avesani},
      year={2026},
      eprint={2608.19745},
      archivePrefix={arXiv},
      primaryClass={quant-ph},
      url={https://arxiv.org/abs/2608.19745}, 
}

@misc{hajomer2026squeezedcoherentstatequantumkey,
      title={Squeezed- and coherent-state quantum key distribution over a deployed hybrid fibre-free-space channel}, 
      author={Adnan A. E. Hajomer and Huy Q. Nguyen and Ivan Derkach and Andreas B. Kidmose and Edoardo Rossi and Mattia Sabatini and Yoann Pietri and Marco Avesani and Francesco Vedovato and Michael Hentschel and Radim Filip and Giuseppe Vallone and Vladyslav Usenko and Tobias Gehring and Soren Forchhammer and Paolo Villoresi and Ulrik L. Andersen},
      year={2026},
      eprint={2608.20088},
      archivePrefix={arXiv},
      primaryClass={quant-ph},
      url={https://arxiv.org/abs/2608.20088}, 
}

@article{zhang2024continuous,
  title={Continuous-variable quantum key distribution system: Past, present, and future},
  author={Zhang, Yichen and Bian, Yiming and Li, Zhengyu and Yu, Song and Guo, Hong},
  journal={Applied Physics Reviews},
  volume={11},
  number={1},
  year={2024},
  publisher={AIP Publishing}
}

@article{diamanti2015distributing,
  title={Distributing secret keys with quantum continuous variables: principle, security and implementations},
  author={Diamanti, Eleni and Leverrier, Anthony},
  journal={Entropy},
  volume={17},
  number={9},
  pages={6072--6092},
  year={2015},
  publisher={MDPI}
}

@article{navascues_optimality_2006,
	title = {Optimality of {Gaussian} {Attacks} in {Continuous}-{Variable} {Quantum} {Cryptography}},
	volume = {97},
	issn = {0031-9007, 1079-7114},
	url = {https://link.aps.org/doi/10.1103/PhysRevLett.97.190502},
	doi = {10.1103/PhysRevLett.97.190502},
	language = {en},
	number = {19},
	urldate = {2023-08-24},
	journal = {Physical Review Letters},
	author = {Navascués, Miguel and Grosshans, Frédéric and Acín, Antonio},
	month = nov,
	year = {2006},
	pages = {190502},
	}

@article{garcia-patron_unconditional_2006,
	title = {Unconditional {Optimality} of {Gaussian} {Attacks} against {Continuous}-{Variable} {Quantum} {Key} {Distribution}},
	volume = {97},
	issn = {0031-9007, 1079-7114},
	url = {https://link.aps.org/doi/10.1103/PhysRevLett.97.190503},
	doi = {10.1103/PhysRevLett.97.190503},
	language = {en},
	number = {19},
	urldate = {2023-08-24},
	journal = {Physical Review Letters},
	author = {García-Patrón, Raúl and Cerf, Nicolas J.},
	month = nov,
	year = {2006},
	pages = {190503},
	}

@article{laudenbach_continuous-variable_2018,
	title = {Continuous-{Variable} {Quantum} {Key} {Distribution} with {Gaussian} {Modulation} -- {The} {Theory} of {Practical} {Implementations}},
	volume = {1},
	issn = {25119044},
	url = {http://arxiv.org/abs/1703.09278},
	doi = {10.1002/qute.201800011},
	language = {en},
	number = {1},
	urldate = {2023-09-06},
	journal = {Advanced Quantum Technologies},
	author = {Laudenbach, Fabian and Pacher, Christoph and Fung, Chi-Hang Fred and Poppe, Andreas and Peev, Momtchil and Schrenk, Bernhard and Hentschel, Michael and Walther, Philip and Hübel, Hannes},
	month = aug,
	year = {2018},
	note = {arXiv:1703.09278 [quant-ph]},
	pages = {1800011},
}

\newpage
\clearpage
\onecolumngrid

\appendix
\section*{APPENDIX}
\subsection{Coherent receiver characterization}
\label{appendix:heterodyne_characterization}
\subsubsection{Phase diverse heterodyne losses}
In this appendix, we provide details concerning the characterization of the losses of the phase-diverse heterodyne receiver used for the computation of $\bar{n}$ and \gls{evm}.
This parameter was determined by a responsivity measurement.
We injected light with known power $P_{\rm in}$ into the signal port of the dual polarization coherent receiver.
A \gls{pc} was used to ensure that only the heterodyne receiver meant for $\bar{n}$ and \gls{evm} was selected.
Then, by scanning $P_{\rm in}$ with a \gls{voa}, we recorded the photo-current of each photo-diode for both \glspl{bpd}.
By assuming a balanced implementation of its optical front-end, we then computed the average responsivity:
\begin{equation}
    \expval{\mathcal{R}} = 2\, \dfrac{ \expval{I_x} + \expval{I_p} }{P_{\rm LO}}\, ,
\end{equation}
where $\expval{I_{x,p}}$ are the average photo-currents measured for the $x$-$p$ quadratures, respectively.
The phase-diverse heterodyne receiver efficiency was then computed as:
\begin{equation}
    \expval{\eta} = \dfrac{h\nu}{e}\, \expval{\mathcal{R}}\, ,
\end{equation}
with $h$ Planck's constant, $\nu$ the optical frequency, and $e$ the electrical charge, leading to a value of $\sim \SI{46.7}{\percent}$.

\subsubsection{QRNG calibration}
\label{appendix:qrng_calibration}
\begin{figure}[h]
    \centering
    \includegraphics{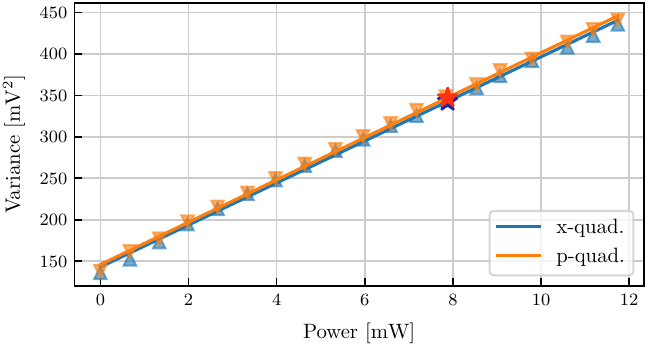}
    \caption{Calibration lines used to estimate the receiver's phase-space resolution $\delta_{x,p}$.
    The corresponding curves were obtained by injecting the vacuum state into the phase-diverse heterodyne receiver while scanning the local oscillator power.
    The blue and red stars indicate the receiver’s operational working point, corresponding to $\delta_{x,p} \sim \SI{0.005}{\sqrt{\snu}}$ with a $P_\text{LO}$ of approximately \SI{7.88}{\milli\watt}.}
    \label{fig:qrng_calibline}
\end{figure}

\begin{figure}[h]
    \centering
    \includegraphics[width=\linewidth]{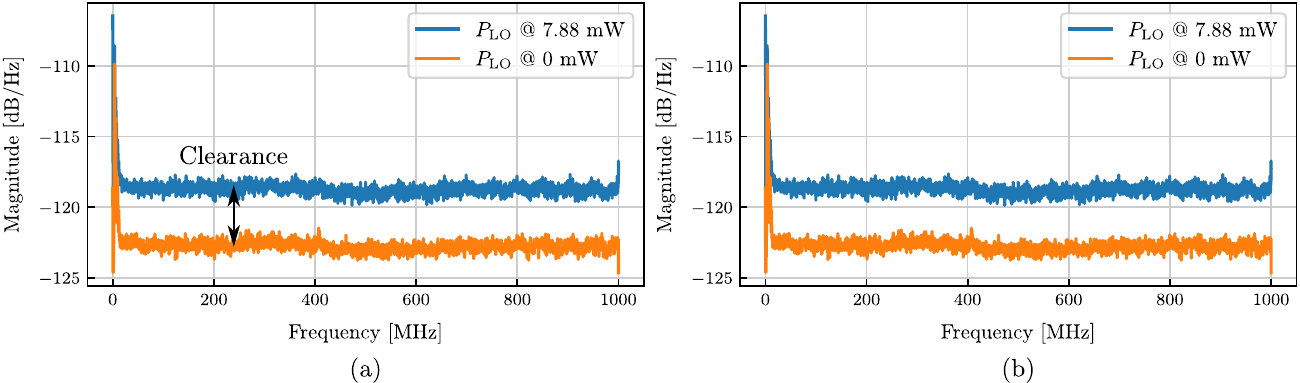}
    \caption{QRNG clearance for both phase-diverse optical heterodyne channels.
    With a local oscillator's power of approximately \SI{7.88}{\milli\watt}, the clearance is approximately \SI{4}{dB} for both measured quadratures.}
    \label{fig:qrng_clearance}
\end{figure}

The \gls{qrng} protocol used in this work required calibration of its receiver to ensure the security of the extracted random numbers.
This can be done by calibrating the shot noise of the phase diverse heterodyne receiver.
If the vacuum is used as an input while scanning the receiver's local oscillator power $P_{\rm LO}$, a variance-$P_{\rm LO}$ curve following a straight trend is obtained.
With the latter angular coefficient $m_{x,p}$, the receiver voltage resolution $\delta_{V_x, V_p}$ set by the \gls{adc} can be rescaled to get $\delta_{x,p}$:
\begin{equation}
    \delta_{x,p} = \dfrac{\delta_{V_x, V_p}}{\sqrt{2\, m_{x,p} P_{\rm LO}}}\, .
    \label{eq:delta_xp_res}
\end{equation}
A plot of such a calibration line for both quadratures is reported in Fig.~\ref{fig:qrng_calibline}.
Note that by taking the angular coefficient, we are not trusting the electronic background noise.
Indeed, the latter is considered classical and thus predictable.
This choice makes the random estimation more conservative but secure against an attacker's potential manipulation of such noise.
Moreover, from the values of the classical electronic background noise and the variance obtained at the operating \gls{lo} power, we can compute the clearance of the device:
\begin{equation}
    {\rm Clearance} = 10\log_{10}\left( \dfrac{\sigma_{\text{LO},x,p}^2 - \sigma_{0,x,p}}{\sigma_{0,x,p}} \right) \sim 4.0~\si{dB}\, ,
\end{equation}
where $\sigma_{\rm LO}^2$ and $\sigma_0^2$ are, respectively, the variance measured when $P_{\rm LO}$ is \SI{0}{\milli\watt} and \SI{7.88}{\milli\watt} (\emph{i.e.}, the \gls{qrng} operating power).
This value is ensured along all the spectrum of the \gls{qrng}, as can be seen from Fig.~\ref{fig:qrng_clearance}.

\subsection{Mean photon number estimation with coherent detection}
\label{appendix:avg_pht}
\begin{figure}[h]
    \centering
    \includegraphics[width=\linewidth]{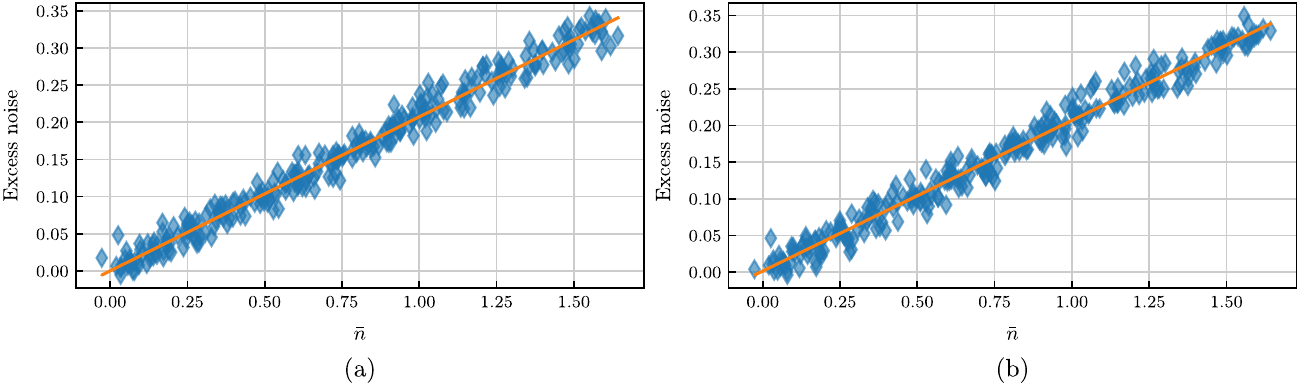}
    \caption{Estimated modulation excess noise, (a) real and (b) imaginary part, computed when dividing the electronic and shot noise by the factor $\left( 1-\beta/4 \right)$.
    To obtain the value of $\sigma_{\rm mod}^2$ if the value of displaced coherent state obtained with discrete modulation is rescaled, we must multiply the result of the fit showed in the figure by $\left( 1-\beta/4 \right)$.}
    \label{fig:mod_excess_noise}
\end{figure}

In this appendix, we further outline the techniques used to estimate the mean photon number $\bar{n}$ with a phase-diverse heterodyne receiver.
To obtain $\bar{n}$ from the phase-diverse heterodyne measurements, the receiver must be calibrated first to map the phase-diverse measurements from voltage units to \gls{snu}.
This consists of computing the receiver's conversion factor, which is expressed as:
\begin{equation}
    k_{x,p} = \dfrac{ \sigma_{V_x, V_p}^2 - \sigma_{(x, p),el}^2}{2}\, ,
\end{equation}
where $\sigma_{V_x, V_p}^2$ and $\sigma_{(x, p),el}^2$ are the variances of the phase-diverse receiver signals when the \gls{lo} and vacuum are injected into the device ports, and when no signals are injected into the device inputs.
After the measurements have been rescaled, we can use Eq.~(\ref{eq:versatile_mean_photon_number_exp}) to determine $\bar{n}$.
The phase-diverse heterodyne signals used to determine $\sigma_{V_x, V_p}^2$ and $\sigma_{(x, p),el}^2$ are not taken directly from the signal used for \gls{cvqkd}.
Indeed, the first is acquired immediately after each \gls{cvqkd} frame ends, to improve performance given the protocol’s sensitivity to noise, while the second is measured only once when the coherent receiver is powered on, as the device’s electronic background noise remains stable over time.
Nevertheless, by analyzing the discrete modulation \gls{cvqkd} signals used for \gls{evm}, we observed that there is additional noise alongside the electronic background noise due to the receiver electronics.
This was inferred by isolating each displaced coherent state of the discrete modulation.
The magnitude of such an addition is given by:
\begin{equation}
    \begin{split}
        \sigma_{\rm mod}^2 &= \tilde{\sigma}_{V_x, V_p}^2 - \sigma_{(x,p), el}^2 - 2\,k_{x,p} \\
        &= \tilde{\sigma}_{V_x, V_p}^2 - \sigma_{V_x, V_p}^2
    \end{split}\,
\end{equation}
with $\tilde{\sigma}_{V_x, V_p}^2$ the variance of the displaced coherent state associated with a discrete modulation \gls{cvqkd} signal, and $2\,k_{x,p}$ the conversion of the coherent state variance \gls{snu} to voltage units.
It is worth noticing that the trend of $\sigma_{\rm mod}^2$ is proportional to $\bar{n}$, as can be seen from Fig.~\ref{fig:mod_excess_noise}.
This can be due to the \gls{adc} and the IQ modulator.
Therefore, to properly rescale the \gls{cvqkd} signal, the contribution of $\tilde{\sigma}_{\rm mod}^2$ must be taken into account, leading to $k_{x,p}$ to be expressed as:
\begin{equation}
    k_{x,p} = \dfrac{\sigma^2_{V_x, V_p} - \sigma_{(x, p), el}^2 - \sigma_{\rm mod}^2}{2}\, .
\end{equation}

\subsection{\gls{evm} for CV-QKD}
\label{appendix:evm}
The aim of this section is to motivate our alternative definition of the \gls{evm} and to show that it converges to $\sqrt{\frac{\eta\xi_{\text{prep}}}{V_A}}$.
\subsubsection{Classical definition of the \gls{evm}}
Let us denote by $\mathcal{C} = \left\{\alpha_k \right\}_{k\in \left\{ 1, \dots, M \right\}}$ Alice's constellation of $M$ complex numbers.
If the transmitter sends $N$ coherent states according to the modulation $\mathcal{C}$ and a heterodyne receiver measures each of them, we can denote by $\left\{ \tilde{\alpha}_{l}\right\}_{l\in \left\{1, \dots, N\right\}}$ the results of each measurement, and we can assign to each of them the constellation point $\alpha_l^{\text{ideal}} \in \mathcal{C}$ that was sent by the transmitter. 
The general definition of the \gls{evm} in the classical case can then be expressed as: 
\begin{equation}
\evm= \sqrt{ \frac{\frac{1}{N}\sum_{l}|\tilde{\alpha}_{l} -\sqrt{\eta}\alpha_l^{\text{ideal}}|^2}{\frac{1}{M}\sum_{k=1}^M |{\alpha}_k|^2}},
\end{equation}
where $\eta$ is the channel efficiency between the IQ modulator output and Alice's measurement.
The \gls{evm} can also be expressed in dB. 
It can also be normalized according to the highest power reached by a state in a constellation (e.g. points in the corner for a QAM), but here we choose the average constellation power, as it makes the comparison between constellations easier and has a direct link with the usual parameter $V_A = 2 \bar{n}$ used in CV-QKD.
Indeed, for a discrete modulation with uniform probability, Alice sends the state $\rho = \frac{1}{M} \sum_{k=1}^M  \proj{\alpha_k}$, such that:
\begin{equation}
    \bar{n} = \tr[\hat{n}\rho] = \frac{1}{M}\sum_{k=1}^M |\alpha_k|^2.
\end{equation}
The classical definition of the \gls{evm} becomes: 
\begin{equation}
\evm = \sqrt{\frac{\frac{1}{N}\sum_{l}|\tilde{\alpha}_{l} -\sqrt{\eta}\alpha_l^{\text{ideal}}|^2}{\bar{n}}}.
\end{equation}

\subsubsection{Quantum definition of the \gls{evm}}
We model the observed noise as \gls{awgn}, a common hypothesis in classical coherent communications, also relevant for our purposes \cite{shafik2006error,shafik_extended_2006,mahmoud2009error,hassun_efffective_nodate}. If we denote by $q^{\text{ideal}}$ a quadrature value from Alice's symbols, we model the measurement outcomes as:
\begin{equation}
    \tilde{q} = \sqrt{\eta}q^{\text{ideal}}+ z,
\end{equation}
where:
\begin{equation}
    z \sim \mathcal{N}\left(\mu = 0, \sigma^2= 1+V_{el}^P+\frac{\eta \xi_{\text{prep}}}{2}\right).
\end{equation}
Here $\xi_{\text{prep}}$ is the preparation excess noise, and $V_{el}^P$ is the electronic noise of Alice's detection in SNU. We consider that both quadratures follow the same model and that measurements are independent and identically distributed.
Note that if the constellation is distorted, so that in addition to the preparation noise, the expectation value of each constellation point has an offset with respect to the ideal point, then the \gls{awgn} hypothesis no longer holds. The computation of a confidence interval below becomes invalid, but the user will only witness more noise, such that when applying the feedback control loop, the minimization of the \gls{evm} will naturally correct the distortion as well as minimize the noise. For a thorough study of the impact of modulation distortions, we refer the reader to \cite{pereira_impact_2023}.

Notice that with the classical definition of the \gls{evm}, even a perfect modulation would get a non-zero \gls{evm} due to the shot noise. 
Therefore, we modify the definition of the \gls{evm} in the following way:
\begin{equation}
\evm_Q = \sqrt{\frac{\frac{1}{N}\sum_{l}|\tilde{\alpha}_{l} -\sqrt{\eta}\alpha_l^{\text{ideal}}|^2 - 1 - V_{el}^P}{\bar{n}}}.
\end{equation}

Note that we can completely characterize the shot noise and the electronic noise experimentally. Here we thus consider $\eta$, $\bar{n}$ and $V_{el}^P$ as perfectly known.
In principle, we should also take into account noise from the DSP and the channel, but these are much harder to characterize: we can only try to limit them as much as possible.

\subsubsection{Confidence interval for the \gls{evm}}
Let us define $\hat{S}$ as:
\begin{align}
    \hat{S} &= \frac{1}{N}\sum_{l=1}^N|\tilde{\alpha}_{l} -\sqrt{\eta}\alpha_l^{\text{ideal}}|^2 \\
    &= \frac{1}{N}\sum_{l=1}^N \left|\frac{1}{\sqrt{2}}(\tilde{q}_{l} +i\tilde{p}_{l}) -\sqrt{\frac{\eta}{2}}\left(q_l^{\text{ideal}} +ip_l^{\text{ideal}}\right)\right|^2 \\
    &= \frac{1}{2N} \sum_{l=1}^N (\tilde{q}_{l} - \sqrt{\eta}q_l^{\text{ideal}})^2 + (\tilde{p}_{l} - \sqrt{\eta}p_l^{\text{ideal}})^2 \\
    &= \frac{1}{2N} \sum_{i=1}^{2N} z_i^2.
\end{align}
Beware that here we used the convention for complex numbers $\alpha = \frac{1}{\sqrt{2}}(q+ip)$. The \gls{evm} definitions become:
\begin{equation}
   \evm = \sqrt{\frac{\hat{S}}{\bar{n}}}, \qquad \evm_Q = \sqrt{\frac{\hat{S} - 1 - V_{el}^P}{\bar{n}}}.
\end{equation}
We have $
    z \sim \mathcal{N}\left(\mu = 0, \sigma^2= 1+V_{el}^P+\frac{\eta \xi_{\text{prep}}}{2}\right) $, so:\begin{align}
     \frac{2N\hat{S}}{\sigma^2} &\sim \chi^2 (2N),
\end{align}
by the definition of a $\chi^2$ distribution. 

The following quantity $\frac{2N\hat{S}}{\sigma^2}$ is a pivotal function (i.e. a random variable whose probability distribution does not depend on the parameter we want to estimate) for the variance of the noise. 
As $N$ is around $10^6$, we can use the fact that if $X\sim \chi^2(k)$ for a large $k$, $\frac{X-k}{\sqrt{2k}}\sim\mathcal{N}(0,1)$ approximately, according to the central limit theorem.
Thus:
\begin{equation}
\frac{\frac{2N\hat{S}}{\sigma^2} - 2N}{\sqrt{4N}} = \sqrt{N}\left(\frac{\hat{S}}{\sigma^2} -1 \right) \sim \mathcal{N}(0,1).
\end{equation}
Let us denote by $F$ the cumulative distribution function of the standard normal distribution:
\begin{equation}
    F\left( x \right) = \frac{1}{2} \left[ 1 + \text{erf}\left( \frac{x}{ \sqrt{2}} \right) \right].
\end{equation}
Let $r \in (0,1)$, and $q_r$ be the quantile of order $r$, so that $F(q_r)=r$. 
With $\delta \in (0,1)$, we can define the confidence interval:
\begin{equation}
    I_\delta (\evm) = \left\{ s \in \nr_+ ~|~ q_{\delta/2} \leq
  \sqrt{N}\left(\frac{\hat{S}}{s} -1 \right)
\leq q_{1-\delta/2} \right\}.
\end{equation}  
A confidence interval is itself a random variable, derived from the estimator. 
It is defined such that:
\begin{equation}
\begin{aligned}
\mathbb{P} \left( \sigma^2 \in I_\delta (\evm) \right) &= \mathbb{P} \left(q_{\delta/2} \leq 
\sqrt{N}\left(\frac{\hat{S}}{\sigma^2} -1 \right)
\leq q_{1-\delta/2} \right) \\
&= F(q_{1-\delta/2}) - F(q_{\delta/2}) \\
&= 1- \delta.
\end{aligned}
\end{equation}
Let $\epsilon = \frac{q_{1-\delta/2}}{\sqrt{N}}$. Noting that $q_{\delta/2} = - q_{1-\delta/2}$ (due to the symmetry of the standard normal distribution), using $ \evm = \sqrt{\frac{\hat{S}}{\bar{n}}}$ and inverting the expression, we can rewrite:
\begin{equation}
    \mathbb{P}\left(
\frac{\evm}{\sqrt{1+ \epsilon}}
\leq 
\frac{\sigma}{\sqrt{\bar{n}}}
\leq 
\frac{\evm}{\sqrt{1 - \epsilon}}
\right) = 1-\delta.
\end{equation}
Using that in the quantum regime, we have $\sigma^2 = 1 + V_{el}^P + \frac{\eta \xi_{\text{prep}}}{2}$, and noting that: 
\begin{equation}
    \evm = \sqrt{\evm_Q^2 +\frac{  1 + V_{el}^P}{\bar{n}}},
\end{equation}
we get:
\begin{equation}
    \mathbb{P}\left(
\sqrt{\frac{\evm_Q^2 -\epsilon\left(\frac{  1 + V_{el}^P}{\bar{n}}\right)}{1+ \epsilon}}
\leq 
\sqrt{\frac{\eta \xi_{\text{prep}}}{V_A}}
\leq 
\sqrt{\frac{\evm_Q^2 +\epsilon\left(\frac{  1 + V_{el}^P}{\bar{n}}\right)}{1- \epsilon}}
\right) = 1-\delta.
\end{equation}
As $N$ increases, the contributions in $\epsilon$ will tend to zero and the value of the quantum \gls{evm} will converge to $\sqrt{\frac{\eta\xi_{\text{prep}}}{V_A}}$.

\subsection{Secret key rate computation with trusted preparation and electronic noises}
\label{appendix:trusted}
\begin{figure*}[t]
\centering
\begin{tikzpicture}[
    box/.style={draw, rounded corners, thick, minimum width=4cm, minimum height=3cm},
    smallbox/.style={draw, rounded corners, thick, minimum width=1cm, minimum height=0.7cm, fill=red!40},
    greenbox/.style={draw, rounded corners, thick, minimum width=1.5cm, minimum height=1cm, fill=green!40},
    detector/.style={draw, thick, fill=orange!50, minimum width=0.6cm, minimum height=0.4cm},
    dashedbox/.style={draw, dashed, rounded corners, thick},
    arrow/.style={-Latex, thick}
]
\definecolor{EPR}{HTML}{60a3bc}
\definecolor{Alice}{HTML}{f6b93b}
\definecolor{Thermal}{HTML}{e55039}
\definecolor{Detector}{HTML}{0c2461}

\coordinate (alice) at (0,0);
\draw[very thick, black, rotate around={-45:(0,0)}] (-0.5,0) -- (0.5,0) ;

\node (etaP) at ([xshift=0.55cm, yshift=-0.55cm]alice.center) {$\eta_P$};

\node[smallbox, fill=Alice] (V) at ([xshift=-2.5cm]alice.center) {$V = V_A + 1$};
\node (A) at ([xshift=-0.4cm, yshift=0.25cm]V.west) {$A$};
\node (B0) at ([xshift=0.4cm, yshift=0.25cm]V.east) {$B_0$};
\node (EPR) at ([xshift=0cm,yshift=0.3cm]V.north) {EPR};
\coordinate (ModeAendarrow) at ([xshift=-1cm]V.west);
\draw[arrow, very thick] (V.west) -- (ModeAendarrow);
\draw[arrow, very thick] (V.east) -- ++(1,0);
\draw[very thick] (V.east) -- (alice.center);
\draw[thick, fill=Detector] ([yshift=0.5cm]ModeAendarrow) arc (90:270:0.5cm) -- cycle;
\node[color=white] at ([xshift=-0.22cm]ModeAendarrow) {H};

\node[smallbox, fill=EPR] (VP) at ([xshift=0cm, yshift=2cm]alice.center) {$V_P=1 + \frac{\xi_{\text{prep}}}{1-\eta_P}$};
\node (P) at ([yshift=-0.4cm, xshift=0.25cm]VP.south) {$P_0$};
\node (Q) at ([yshift=0.4cm, xshift=0.25cm]VP.north) {$Q$};
\node (EPR) at ([yshift=0cm,xshift=-0.6cm]VP.west) {EPR};
\draw[arrow, very thick] (VP.south) -- ++(0,-1);
\draw[arrow, very thick] (VP.north) -- ++(0,1);
\draw[very thick] (VP.south)--(alice.center);

\draw[arrow, very thick] (alice.center) -- ++(0,-1);
\node (Pout) at ([xshift=-0.3cm, yshift=-0.5cm]alice.center) {$P_1$};
\coordinate (Aoutarrow) at ([xshift=2cm]alice.center);
\draw[arrow, very thick] (alice.center) -- (Aoutarrow);
\node (B1) at ([xshift=0.8cm, yshift=0.25cm]alice.center) {$B_1$};

\node (Awest) at ([xshift=-0.6cm]ModeAendarrow) {};
\node (Aeast) at ([xshift=0.3cm]Aoutarrow) {};
\node (Asouth) at ([yshift=-1.1cm]alice) {};
\node (Anorth) at ([yshift=1.1cm]VP.north) {};
\node[smallbox, fill=none, fit = (V) (A) (B0) (EPR) (alice) (VP) (P) (Q) (Awest) (Aeast) (Asouth) (Anorth), label=below:Alice] {};


\coordinate (eve) at (4.7,0);
\draw[very thick, black, rotate around={-45:(eve)}] ([xshift=-0.5cm]eve) -- ([xshift=0.5cm]eve);

\node (T) at ([xshift=0.55cm, yshift=-0.55cm]eve.center) {$T$};

\draw[very thick] (V.east) -- (eve.center);

\node[smallbox, fill=Thermal] (n) at ([xshift=0cm, yshift=2cm]eve.center) {$n=1 + \frac{T\xi}{1-T}$};
\node (Z) at ([yshift=-0.4cm, xshift=0.25cm]n.south) {$Z_0$};
\node (Thermal) at ([xshift=0cm,yshift=0.3cm]n.north) {Thermal};
\draw[arrow, very thick] (n.south) -- ++(0,-1);
\draw[very thick] (n.south)--(eve.center); 

\draw[arrow, very thick, color=gray] (eve.center) -- ++(0,-1);
\node[color=gray] (Zout) at ([xshift=-0.3cm, yshift=-0.5cm]eve.center) {$Z_1$};
\coordinate (Eveoutarrow) at ([xshift=+2cm]eve.center);
\draw[arrow, very thick] (eve.center) -- (Eveoutarrow);
\node (B2) at ([xshift=0.8cm, yshift=0.25cm]eve.center) {$B_2$};

\node (Ewest) at ([xshift=-0.3cm]n.west) {};
\node (Eeast) at ([xshift=0.1cm]Eveoutarrow) {};
\node (Esouth) at ([yshift=-1.1cm]eve) {};

\node[smallbox, fill=none, fit = (Thermal) (Z) (Zout) (n) (eve) (T) (B2) (Ewest) (Eeast) (Esouth), label=below:{Quantum channel ($T,\xi$)}] {};

\coordinate (bob) at (10.1,0);

\draw[very thick] (eve.east) -- (bob);

\draw[very thick, black, rotate around={-45:(bob)}] ([xshift=-0.5cm]bob) -- ([xshift=0.5cm]bob);
\node (etaD) at ([xshift=0.55cm, yshift=-0.55cm]bob.center) {$\eta_D$};

\node[smallbox, fill=EPR] (VD) at ([xshift=0cm, yshift=2cm]bob.center) {$V_D=1 + \frac{2V_{\text{el}}}{1-\eta_D}$}; 
\node (F) at ([yshift=-0.4cm, xshift=0.25cm]VD.south) {$F_0$};
\node (G) at ([yshift=0.4cm, xshift=0.25cm]VD.north) {$G$};
\node (EPR) at ([yshift=0cm,xshift=-0.6cm]VD.west) {EPR};
\draw[arrow, very thick] (VD.south) -- ++(0,-1);
\draw[arrow, very thick] (VD.north) -- ++(0,1);
\draw[very thick] (VD.south)--(bob.center);

\draw[arrow, very thick] (bob.center) -- ++(0,-1);
\node (Pout) at ([xshift=-0.3cm, yshift=-0.5cm]bob.center) {$F_1$};
\coordinate (Bobendarrow) at ([xshift=+2cm]bob.center);
\draw[arrow, very thick] (bob.center) -- (Bobendarrow);
\node (B3) at ([xshift=0.8cm, yshift=0.25cm]bob.center) {$B_3$};

\draw[thick, fill=Detector] ([yshift=-0.5cm]Bobendarrow) arc (-90:90:0.5cm) -- cycle;
\node[color=white] at ([xshift=+0.22cm]Bobendarrow) {H};

\node (Beast) at ([xshift=0.6cm]Bobendarrow) {};
\node (Bsouth) at ([yshift=-1.1cm]bob) {};
\node (Bnorth) at ([yshift=1.1cm]VD.north) {};
\node[smallbox, fill=none, fit = (F) (G) (EPR) (bob) (VD) (Beast) (Bsouth) (Bnorth), label=below:Bob] {};
\end{tikzpicture}
\caption{Schematic of the different modes involved in the protocol with trusted preparation and detection noise. $\mathbb{H}$ denotes a heterodyne measurement, $V_A$ is Alice's modulation variance, $\xi_{\text{prep}}$ is the measured preparation excess noise, $\eta_P$ and $\eta_D$ respectively denote the transmittances of the beam splitters injecting the preparation noise and the detection noise ($\eta_D$ can be interpreted as the detection efficiency, while we will take $\eta_P \rightarrow 1$), $T$ and $\xi$ are the channel's transmittance and excess noise, and $V_{\text{el}}$ is the measured electronic noise variance of the detector at Bob's side.}
\label{figure:Trusted_SKR}
\end{figure*}
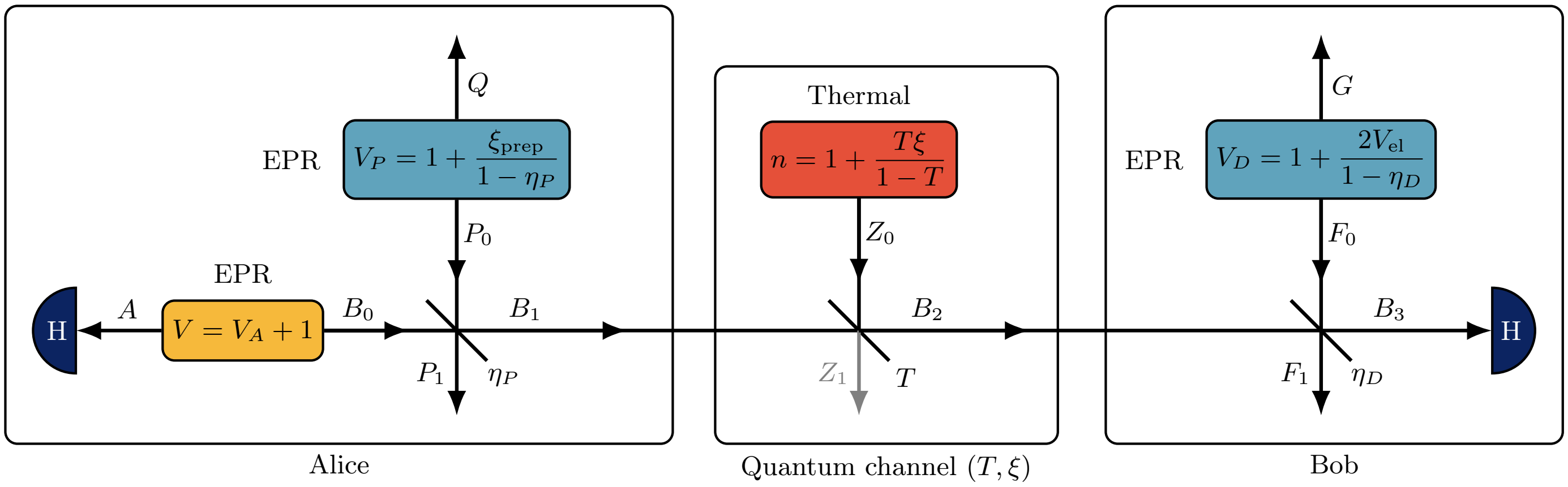

\subsubsection{Secret key rate}
We consider the case of a Gaussian modulation and asymptotic collective attacks, under which we can use the Devetak-Winter formula for the secret key rate (in bits per channel use) \cite{devetak_distillation_2005}. In the case of reverse reconciliation:
\begin{equation}
    r = \beta I(X:Y) - \chi(Y:E),
\end{equation}
where $X$ and $Y$ are Alice and Bob's classical registers at the end of the protocol, $E$ is Eve's quantum register and $\beta$ is the reconciliation efficiency.

\subsubsection{Mutual information}
If $X$ and $Y$ are two correlated Gaussian classical random variables, one can show that:
\begin{equation}
I(X:Y) = \frac{1}{2}\log_2 \left( 1+ \frac{\mathrm{Cov}(X,Y)^2}{\mathbb{V}(X)\mathbb{V}(Y) - \mathrm{Cov}(X,Y)^2}\right).
\end{equation}
A heterodyne measurement yields two quadrature measurements per symbol with the same statistics, so the mutual information per symbol is twice that value, and the $\half$ prefactor disappears. 

In SNU, the covariance matrix of the observed data for a state of incoming covariance matrix $\Gamma$ is $\frac{\Gamma + \mathbb{I}}{2}$ when all the modes are measured using heterodyne detection (as can be seen e.g. in Eq. (B.21) of \cite{laudenbach_continuous-variable_2018}).
We can thus compute $\mathrm{Cov}(X,Y), \mathbb{V}(X)$ and $\mathbb{V}(Y)$ from our derivation of the final covariance matrix below. We get $\mathrm{Cov}(X,Y) = \frac{C_{AB}}{2}$, $\mathbb{V}(X) = \frac{V+1}{2}$ and $\mathbb{V}(Y) = \frac{\tilde{V}_B+1}{2}$, which simplifies to:
\begin{equation}
    I(X:Y) = \log_2 \left( 1+ \frac{\eta_DT\eta_P(V - 1)}{2+ 2V_{\text{el}}+ \eta_D T(\xi+\xi_{\text{prep}})}\right) ,
\end{equation}
so when taking the limit $\eta_P \rightarrow 1$,  we recover the well-known formula \cite{fossier_improvement_2008}:
\begin{align*}
    I(X:Y) &= \log_2 \left( 1+ \frac{\eta_DT(V - 1)}{2+ 2V_{\text{el}}+ \eta_D T(\xi+\xi_{\text{prep}})}\right).
\end{align*}

\subsubsection{Holevo information}
The Holevo information is defined as:
\begin{align}
    \chi(Y:E) &= S(E) - S(E|Y), 
\end{align}
where $S$ is the von Neumann entropy. When no noise is trusted, Eve is considered to be responsible for all the observed noise. 
Eve thus purifies the state shared by Alice and Bob, such that $\chi(Y:E) = S(AB) - S(A|Y)$. 
Indeed, for a pure state $\rho_{ABE}$, its partial traces have the same entropies ($S(E)=S(AB)$) due to the Schmidt decomposition.
Trusting a source of noise amounts to considering that Eve is not responsible for this noise, such that $\rho_{ABE}$ is no longer pure. 
There exist additional modes purifying $\rho_{ABE}$ to which neither Eve nor Alice and Bob have access. 
We can model both the preparation noise and the detection noise as mixing our signal with a thermal state through a beam splitter. 
But as we want to preserve the purity of the overall state, we purify the thermal states as EPR (two-mode squeezed vacuum) states, where only one mode is sent to the beam splitter. 
This way:
\begin{align}
    \chi(Y:E) &= S(E) - S(E|Y) \\
    &=S(ABPQFG) - S(APQFG|Y),
\end{align}
where $P,Q$ are the modes purifying the trusted preparation noise, and $F,G$ are the modes purifying the trusted detection noise. 
If one knows the covariance matrix of the state shared by Alice, Bob and the purifying modes of the trusted noise sources, the Gaussian optimality theorem \cite{navascues_optimality_2006,garcia-patron_unconditional_2006} implies that the Holevo information is maximized for the Gaussian state having the same covariance matrix as the one we inferred. 
Hence, we can consider the maximal Holevo information to be a function solely of the covariance matrix of the state. 
The computation of the Holevo information then amounts to the computation of the symplectic eigenvalues of $\Gamma_{AB_3P_1QF_1G}$ and $\Gamma_{AP_1QF_1G_{|b}}$, the covariance matrices of the final states before and after Bob's measurement. 
Indeed, for $\rho^G$ a Gaussian state, the von Neumann entropy of this state becomes \cite{serafini_quantum_2021}:
\begin{equation}
    S(\rho^G) = \sum_{i=1}^m g(\nu_i),
\end{equation}
with $m$ the number of modes and where:
\begin{equation}
g(\nu) = \frac{\nu+1}{2}\log_2\left(\frac{\nu+1}{2}\right) - \frac{\nu-1}{2}\log_2 \left(\frac{\nu-1}{2}\right).
\end{equation}

The symplectic eigenvalues of $\Gamma_{AB_3P_1QF_1G}$ and $\Gamma_{AP_1QF_1G_{|b}}$ are respectively equal to the absolute values of the eigenvalues of $i\Omega\Gamma_{AB_3P_1QF_1G}$ and $i\Omega\Gamma_{AP_1QF_1G_{|b}}$ (with $\Omega=\oplus_{i=1}^m \mdd{0}{1}{-1}{0}$ the symplectic form), which can be computed numerically. 

\subsubsection{Computation of the covariance matrices}
The covariance matrix of an EPR state with variance \(V\) is given by:
\begin{equation}
\Gamma_{\text{EPR}}(V) =
\begin{bmatrix}
V\cdot \mathbb{I}_2 & \sqrt{V^2 - 1} \cdot \sigma_z \\
\sqrt{V^2 - 1} \cdot \sigma_z & V \cdot \mathbb{I}_2
\end{bmatrix}.
\end{equation}
We denote by $Y^{BS}$ the orthogonal matrix corresponding to the transformation by a beam splitter of transmittance $\eta$: \begin{equation}
Y^{BS} = \begin{bmatrix}
\sqrt{\eta} \cdot \mathbb{I}_2 & \sqrt{1 - \eta} \cdot \mathbb{I}_2 \\
 -\sqrt{1 - \eta} \cdot \mathbb{I}_2 & \sqrt{\eta} \cdot \mathbb{I}_2
\end{bmatrix}.
\end{equation}
The modes on which the beam splitter acts are specified as a subscript. 
In the entanglement-based version of the protocol, Alice prepares the EPR state with covariance matrix $\Gamma_{AB_0} = \Gamma_{\text{EPR}}(V_A + 1)$. 
We note $V=V_A+1$ Alice's variance. She will send the mode $B$ to Bob and perform a heterodyne measurement (see Fig.~\ref{figure:Trusted_SKR}) on mode $A$. 
Upon receiving the mode $B$, Bob will also perform a heterodyne measurement. 
To take into account the preparation noise, the mode $B_0$, which is to be forwarded to Bob, is mixed through a beam splitter with one mode ($P$, the mode $Q$ staying untouched) of an EPR state of variance $V_P = 1+\frac{\xi_{\text{prep}}}{1-\eta_P}$, with $\xi_{\text{prep}}$ the preparation excess noise and $\eta_P$ the transmittance of the corresponding beam splitter \cite{usenko_trusted_2016}.
We then get the following covariance matrices for these respective modes: 
\begin{align}
\Gamma_{AB_1P_1Q} &= Y^{BS}_{BP} \left[ \Gamma_{AB_0} \oplus \Gamma_{P_0Q} \right] (Y^{BS}_{BP})^T.
\end{align}

\begin{align}
\Gamma_{AB_1P_1Q} &= \begin{bmatrix}
V\cdot \mathbb{I}_2 & \sqrt{\eta_P(V^2 - 1)} \cdot \sigma_z & -\sqrt{(1-\eta_P)(V^2 - 1)} \cdot \sigma_z & 0 \\
\sqrt{\eta_P(V^2 - 1)} \cdot \sigma_z & [\eta_PV + (1-\eta_P)V_P]\cdot \mathbb{I}_2 & \sqrt{\eta_P(1-\eta_P)}(V_P-V)\cdot \mathbb{I}_2 & \sqrt{(1-\eta_P)(V_P^2 - 1)}\cdot \sigma_z \\
-\sqrt{(1-\eta_P)(V^2-1)} \cdot \sigma_z & \sqrt{\eta_P(1-\eta_P)}(V_P-V)\cdot \mathbb{I}_2  & [(1-\eta_P)V+\eta_P V_P] \cdot \mathbb{I}_2 & \sqrt{\eta_P(V_P^2 - 1)} \cdot \sigma_z \\
0 & \sqrt{(1-\eta_P)(V_P^2 - 1)}\cdot \sigma_z & \sqrt{\eta_P(V_P^2 - 1)} \cdot \sigma_z & V_P \cdot \mathbb{I}_2
\end{bmatrix}
\end{align}
At the output of Alice's station, the mode $B_1$ enters the quantum channel, characterized by a transmittance $T$ and an excess noise $\xi$. 
Such a channel is described by mixing the mode $B_1$ with a mode $Z$, consisting of a thermal state of covariance matrix $n\mathbb{I}_2$ with $n = 1+\frac{T\xi}{1-T}$, which is then traced out at the output of the beam splitter: 
\begin{equation}
\begin{split}
\Gamma_{AB_2P_1Q} &= \text{Tr}_Z[\Gamma_{AB_2Z_1P_1Q}] \\
&=  \text{Tr}_Z\left[Y^{BS}_{BZ}  \Gamma_{AB_1Z_0P_1Q} (Y^{BS}_{BZ})^T\right]\\
&=
\end{split}
\end{equation}
\begin{center}
$\begin{bmatrix}
V\cdot \mathbb{I}_2 & \sqrt{T\eta_P(V^2 - 1)} \cdot \sigma_z & -\sqrt{(1-\eta_P)(V^2 - 1)} \cdot \sigma_z & 0 \\
\sqrt{T\eta_P(V^2 - 1)} \cdot \sigma_z & [1 + T(\eta_PV + (1-\eta_P)V_P - 1 +\xi)]\mathbb{I}_2 & \sqrt{T\eta_P(1-\eta_P)}(V_P-V)\cdot \mathbb{I}_2 & \sqrt{T(1-\eta_P)(V_P^2 - 1)}\cdot \sigma_z \\
-\sqrt{(1-\eta_P)(V^2-1)} \cdot \sigma_z & \sqrt{T\eta_P(1-\eta_P)}(V_P-V)\cdot \mathbb{I}_2  & [(1-\eta_P)V+\eta_P V_P] \cdot \mathbb{I}_2 & \sqrt{\eta_P(V_P^2 - 1)} \cdot \sigma_z \\
0 & \sqrt{T(1-\eta_P)(V_P^2 - 1)}\cdot \sigma_z & \sqrt{\eta_P(V_P^2 - 1)} \cdot \sigma_z & V_P \cdot \mathbb{I}_2
\end{bmatrix}$
\end{center}
Finally, the mode $B$ enters Bob's station. 
To model the efficiency of Bob's detector $\eta_D$ and the trusted detector (or electronic) noise $V_{\text{el}}$, we again couple the mode $B$ with one mode (mode $F$, the mode $G$ being untouched) of an EPR state of variance $V_D = 1+\frac{2V_{\text{el}}}{1-\eta_D}$, through a beam splitter of transmittance $\eta_D$, where $V_{\text{el}}$ is the electronic noise variance. 
We have:
\begin{equation}
\Gamma_{AB_3P_1QF_1G} = Y^{BS}_{BF} \left[ \Gamma_{AB_2P_1Q} \oplus \Gamma_{F_0G} \right] (Y^{BS}_{BF})^T.
\end{equation}
Finally:
\begin{align}
\Gamma_{AB_3P_1QF_1G} &=
\begin{bmatrix} 
V\cdot \mathbb{I}_2 & C_{AB} \cdot \sigma_z & C_{AP} \cdot \sigma_z & 0 & C_{AF} \cdot \sigma_z & 0\\
C_{AB} \cdot \sigma_z & \tilde{V}_B\mathbb{I}_2 & C_{BP}\cdot \mathbb{I}_2 & C_{BQ}\cdot \sigma_z & C_{BF}\mathbb{I}_2 & C_{BG}\sigma_z \\
C_{AP} \cdot \sigma_z & C_{BP}\cdot \mathbb{I}_2  & \tilde{V}_P \cdot \mathbb{I}_2 & C_{PQ} \cdot \sigma_z & C_{PF}\cdot \mathbb{I}_2 & 0 \\
0 & C_{BQ}\cdot \sigma_z & C_{PQ} \cdot \sigma_z & \tilde{V}_Q  \cdot \mathbb{I}_2 & C_{QF}\cdot \sigma_z  & 0 \\
C_{AF}\cdot \sigma_z & C_{BF}\mathbb{I}_2 & C_{PF}\cdot \mathbb{I}_2 & C_{QF} \cdot \sigma_z &\tilde{V}_F \mathbb{I}_2 & C_{FG} \sigma_z  \\
0 & C_{BG} \sigma_z & 0 & 0 & C_{FG} \sigma_z  & \tilde{V}_G \mathbb{I}_2 
\end{bmatrix}
\end{align}
where:
\begin{align*}
    C_{AB} &= \sqrt{\eta_DT\eta_P(V^2 - 1)} \\
    C_{AP} &= -\sqrt{(1-\eta_P)(V^2 - 1)} \\
    C_{AF} &= -\sqrt{(1-\eta_D)T\eta_P(V^2 - 1)} \\
    \tilde{V}_{B} & = \eta_D(1 + T(\eta_PV + (1-\eta_P)V_P - 1 +\xi)) + (1-\eta_D) V_D\\
    C_{BP} &= \sqrt{\eta_DT\eta_P(1-\eta_P)}(V_P-V) \\
    C_{BQ} &= \sqrt{\eta_DT(1-\eta_P)(V_P^2 - 1)} \\
    C_{BF} &= \sqrt{\eta_D(1-\eta_D)}(V_D - 1 - T(\eta_PV + (1-\eta_P)V_P - 1 +\xi)) \\
    C_{BG} &= \sqrt{(1-\eta_D)(V_D^2 - 1)}\\
    \tilde{V}_P &= (1-\eta_P)V+\eta_P V_P\\
    C_{PQ} &= \sqrt{\eta_P(V_P^2 - 1)} \\
    C_{PF} &= - \sqrt{(1-\eta_D)T\eta_P(1-\eta_P)}(V_P-V)\\
    \tilde{V}_Q &= V_P \\
    C_{QF} &= -\sqrt{(1-\eta_D)T(1-\eta_P)(V_P^2 - 1)} \\
    \tilde{V}_F &= (1-\eta_D)(1 + T(\eta_PV + (1-\eta_P)V_P - 1 +\xi))+\eta_D V_D\\
    C_{FG} &= \sqrt{\eta_D(V_D^2 -1)} \\
    \tilde{V}_G & = V_D.
\end{align*}
This is consistent with the existing literature \cite{usenko_trusted_2016}, although here we make a clear and important difference between $\eta_P$ and $\eta_D$.
We now need to compute the covariance matrix of the state after Bob's measurement. First, let us rearrange the modes of the matrix to make the blocks with respect to mode $B$ appear explicitly: 
\begin{equation}
    \Gamma_{AP_1QF_1GB_3} = \begin{pmatrix}
    \sigma_{APQFG} & \sigma_{APQFGB} \\
    \sigma_{APQFGB}^T & \tilde{V}_B \mathbb{I}_2
\end{pmatrix}.
\end{equation}
After Bob's measurement, we thus get:
\begin{align}
    \Gamma_{AP_1QF_1G_{|b}} &= \sigma_{APQFG} - \sigma_{APQFGB} \left(\tilde{V}_B \mathbb{I}_2 + \mathbb{I}_2 \right)^{\text{MP}}\sigma_{APQFGB} ^T \\
    &= \sigma_{APQFG} - \frac{1}{\tilde{V}_B+1}\sigma_{APQFGB} \sigma_{APQFGB} ^T,
\end{align}
where MP is the Moore-Penrose inverse. 

\subsubsection{Discussion}

While we know how to physically measure and interpret the parameters $\xi_{\text{prep}}, T, \xi, V_{\text{el}}$ and the efficiency of the detector $\eta_D$, here the parameter $\eta_P$ is totally virtual and is taken as tending to 1 (while maintaining a fixed $\xi_{\text{prep}}$). 
Indeed, in the absence of trusted noise ($\xi_{\text{prep}} = 0$), our scheme should get back to the (untrusted preparation noise) standard one.
The simplest way to make the trusted preparation noise protocol consistent with the standard one is thus to take $\eta_P \rightarrow 1$, otherwise the variances (and hence powers) of the mode sent by Alice in both cases are not comparable. 
However, we emphasize that this only applies to $\eta_P$, as $\eta_D \rightarrow 1$ means considering a perfect detection efficiency. 

\end{document}